\documentclass{iopconfser}
\usepackage[utf8]{inputenc}
\usepackage[T1]{fontenc}
\usepackage{amsmath,amssymb,amsfonts}
\usepackage{mathrsfs}
\usepackage{physics}
\usepackage{bm}
\usepackage{enumitem}
\usepackage{graphicx}
\usepackage{xcolor} % Enables colour-coded coauthor corrections.
\usepackage{comment}
\usepackage{braket}
\usepackage{url}
\usepackage[colorlinks=true, citecolor=blue, urlcolor=blue]{hyperref}
\usepackage{booktabs}
\usepackage{array}
\usepackage{longtable}

\usepackage[nameinlink]{cleveref}
\usepackage{graphicx}  % For including figures
\usepackage{bbold}

\usepackage{booktabs}
\usepackage{slashed}
\usepackage{moresize}
\usepackage[normalem]{ulem}
\newcommand{\bL}{\begin{Large}}
\newcommand{\eL}{\end{Large}}

\newcommand{\bea}{\begin{eqnarray}}
\newcommand{\eea}{\end{eqnarray}}
\newcommand{\be}{\begin{equation}}
\newcommand{\ee}{\end{equation}}

\usepackage[colorinlistoftodos]{todonotes}
\usepackage{appendix}

\definecolor{DMSVAdditionBrown}{RGB}{128,64,0}
\definecolor{black}{RGB}{0,119,48} % Notation and technical revisions in green.
\usepackage{longtable}

\newcommand{\diag}{\operatorname{diag}}
\newcommand{\sinc}{\operatorname{sinc}}

\newcommand{\HS}{\mathrm{HS}}

\newcommand{\GR}{\mathrm{GR}}

\newcommand{\coh}{\mathrm{coh}}

\newcommand{\kvec}{\bm{k}}

\newcommand{\mcI}{\mathcal I}

\newcommand{\figmaybe}[2]{\IfFileExists{#1}{\includegraphics[width=#2\linewidth]{#1}}{\fbox{\parbox{.85\linewidth}{Figure file \texttt{#1} is in the companion ZIP bundle.}}}}

\newcommand{\Ntwo}{N_{2p}}
\newcommand{\Ncoh}{N_{\rm coh}}

\newcommand{\Mpl}{M_{\rm Pl}}

\newcommand{\Ncloud}{N_{\rm cloud}^{\rm coh}}

\begin{document}

\begin{flushleft}
KCL-PH-TH/2026-{\bf 25}
\end{flushleft}

\title{Squeezed Gravitons as a probe of Quantum Gravity}

\author{Panagiotis Dorlis$^{1}$, Nick E. Mavromatos$^{2,3,4,\star}$ and Sarben Sarkar$^{3}$}

%\vspace{0.2cm}
\affil{$^1$International Centre for Theoretical Physics Asia-Pacific (ICTP-AP),
University of Chinese Academy of Sciences (UCAS), 100190 Beijing, China}
\affil{$^2$Physics Division, School of Applied Mathermatical and Physical Sciences, National
Technical University of Athens, Zografou Campus, Athens 15780, Greece}

%\vspace{0.2cm}
\affil{$^3$Department of Physics, King's College London, Strand London WC2R 2LS, UK}

\affil{$^4$Associate member, Institute for Astronomy, Astrophysics, Space Applications and Remote Sensing,
National Observatory of Athens, 15236 Penteli, Greece}

%\vspace{0.2cm}

\email{psdorlis0@gmail.com}

\email{nikolaos.mavromatos@kcl.ac.uk (Corresponding author)}

\email{sarben.sarkar@kcl.ac.uk}

%\vspace{0.2cm} 
\begin{abstract}

Despite decades of serious theoretical work, Quantum Gravity still eludes us. The quantum nature of the gravitational interaction, if any, remains experimentally untested. One major challenge is the difficulty of detecting individual gravitons, the hypothetical quantum particles of the gravitational field. Dyson argued that such a detection might be fundamentally impossible, since a detector sensitive enough to register a single graviton could collapse into a black hole. However, this does not necessarily rule out the possibility of detecting quantum effects of gravity through collective phenomena.
Recently we have presented an astrophysical mechanism
{whereby rotating black holes surrounded by clouds of massive axion-like particles can generate large numbers of correlated squeezed gravitons. In this talk, we explore how the above quantum gravitational effects might manifest themselves in gravitational-wave detectors through quantum ``noise'' in the state of the squeezed gravitons, whose statistical properties reflect the underlying quantum state of the gravitational field.  Under suitable conditions, these could give rise to gravitational-wave signals exhibiting non-classical features, such as sub-Poissonian statistics and entanglement between polarisation states. {For an illustrative long-lived-cloud benchmark, we estimate a strong suppression of squeezed-graviton occupation in the soft-partner momentum region associated with coherent resonance, compared with the dominant squeezed-vacuum channel; the estimate relies on an isotropic approximation and a conditional lifetime choice}. We conclude with a brief discussion of the mathematical framework for identifying these signatures in future interferometric detectors and of the prospects for their experimental detection.}
By connecting quantum optics, particle physics, black-hole physics, and gravitational-wave astronomy, this scenario suggests a possible new way to investigate the quantum nature of gravity through collective effects. 

\end{abstract}

\begin{flushleft}
$^\star$ Plenary speaker.
\end{flushleft}

%\vspace{0.2cm} 
\section{Introduction and Motivation}\label{sec:intro}

%\vspace{0.2cm}

Quantum gravity (QG) still eludes us. Despite serious theoretical attempts for decades, there is still no ultra-violet (UV) complete theoretical model available, which incorporates the Standard Model (SM) of particle physics in  a phenomenologically realistic way, explaining in parallel the dynamical emergence of the spacetime, a property known as ``background independence''. Major  background independent formal approaches to QG are loop quantum gravity~\cite{loop} and loop quantum cosmology~\cite{loop2}, spin-foam models~\cite{foam,Asante:2020qpa,Oriti:2001qu}, and group field theory~\cite{Oriti:2006se,Oriti:2013aqa}.

String/brane theory~\cite{str,Polchinski:1996na}, at least in its conventional world-sheet formulation, provides a UV-complete framework for the quantisation of gravity. Furthermore, it offers a framework in which the SM can be accommodated within the target-space low-energy effective field theory, with some phenomenological success. Nevertheless, the conventional world-sheet formulation remains intrinsically background dependent.\footnote{See, however, Ref.~\cite{Hull:2026zbx} for preliminary progress towards background independence within the framework of string field theory.}

{Despite this limitation, string/brane theory gives rise to consistent low-energy effective field theories describing weakly curved gravitational backgrounds, away from black holes and other regions where spacetime curvature becomes large. At energy scales well below the string scale $M_s$ (the characteristic mass scale of string excitations), these theories provide systematic extensions of General Relativity (GR), involving an infinite series of higher-curvature and higher-derivative corrections. Such corrections can lead, in principle, to testable departures from the predictions of GR. Furthermore, the sectors of these effective theories relevant to particle-physics can exhibit phenomenology beyond that of the SM (BSM), potentially involving new physics at energy scales higher than that of present-day colliders. }

Alternatively, Verlinde has proposed that gravity is not a fundamental interaction but rather an emergent, \emph{entropic} force associated with information encoded in the relative positions of entangled material bodies~\cite{Verlinde}. Within this framework, Verlinde has further argued that the same mechanism can account for the dark-energy component responsible for the present-day accelerated expansion of the Universe~\cite{Verlinde2}. In such an approach, the quantisation of gravity is not required, nor does spacetime need to emerge dynamically from more fundamental degrees of freedom.

If gravity is quantised, as are the other known fundamental interactions,
the gravitational field should possess quantised excitations; their
nature is fixed at low energies largely independently of the ultraviolet
completion. The long range of the gravitational interaction requires these
quanta to be massless, while their coupling to the conserved, symmetric energy--momentum tensor
$T_{\mu\nu}$ requires a symmetric rank-two gauge field, whose gauge
invariance (guaranteed by $\partial_\mu T^{\mu\nu}=0$) leaves only the
two helicity-$\pm 2$ polarisations physical. Lorentz
invariance of the soft-emission amplitudes  forces this coupling to be
universal, so that the equivalence principle emerges as a consequence
rather than as an input~\cite{Weinberg:1964ew,Weinberg:1965rz}. The elementary
excitation of a quantised gravitational field is therefore a massless
spin-two boson, the \emph{graviton}, and consistent self-interaction of
such a field reproduces general relativity at low
energies~\cite{Deser:1969wk,Feynman:1996kb}. Despite its central role in quantum theories of gravity, the graviton has so far eluded experimental detection. As argued by Dyson~\cite{Dyson:2013hbl}, a major obstacle to the detection of individual gravitons is that it might be fundamentally impossible: a detector sufficiently sensitive to register a single graviton, \emph{i.e.}, one operating at the Planck-length scale, could itself undergo gravitational collapse and form a black hole.

This argument, however, does not necessarily preclude the indirect detection of gravitons through their quantum fluctuations, which may manifest themselves as quantum noise in interferometric experiments. In particular, the statistical properties of such noise encode information about the underlying gravitational quantum state, potentially leading to enhanced observable effects when the gravitons are in squeezed states~\cite{Amelino-Camelia:1998mjq,Amelino-Camelia:2001dbf,Parikh:2020fhy,Parikh:2020kfh,Parikh:2020nrd,Parikh:2023zat}.

{Indeed, by idealising the two mirrors at the endpoints of an interferometer arm as freely falling test particles in a weak gravitational field~\cite{Parikh:2020kfh,Parikh:2020fhy}, quantum fluctuations of the graviton field can be understood as inducing quantum fluctuations in the relative separation of the particles about their classical geodesic trajectories. These fluctuations depend on the quantum state of the graviton field. In particular, for the vacuum state, detecting the contribution of a single graviton would require a characteristic root-mean-square (rms) displacement fluctuation $\sigma_0$ in the relative separation $\xi(t)$ of the geodesics (where $t$ denotes time) of order \begin{align} \sigma_0 \sim \ell_{\rm P}\,\omega_{\rm max}\,\xi_0\,. \end{align} Here $\ell_{\rm P} $  is the Planck length, $\omega_{\rm max}$ is the maximum frequency accessible to the detector, and $\xi_0$ is the equilibrium length of the interferometer arm.  A typical interferometric detectors operates at resonance $\omega_{\rm max}\, \xi_0 \simeq 1$~\cite{Parikh:2020kfh}. Resolving a single graviton in an interferometric detector would require}
displacement sensitivity of order the Planck length;  since a single graviton induces an arm-length ($L$) change
{$\delta L \sim \ell_{\rm P}$, the uncertainty principle requires mirror masses}
$M \gtrsim c^2 L/G$; the mirror Schwarzschild radius exceeds the arm
{length~\cite{Dyson:2013hbl}. This difficulty}
is specific to interferometric schemes: stimulated single-graviton
absorption in massive quantum acoustic resonators may be within
experimental reach~\cite{Tobar:2023ksi}, although such a detection alone
would not establish the quantisation of gravity, since the same signal can
be reproduced by a classical gravitational wave~\cite{Carney:2023nzz}.
The situation changes if the gravitons are in a squeezed state. For a
{single mode with squeezing parameter $r$, the rms detector displacement noise $\sigma$ is estimated, in the model considered there, to be enhanced relative to its vacuum value}
$\sigma_0$ (see Appendix~\ref{sec:squeezed}):
\begin{align}\label{sigmasq}
\sigma_{\rm squeeze} = \sigma_0 \sqrt{\cosh(2r)} \,,
\end{align}
which grows as $e^{r}/\sqrt{2}$ for $r \gg 1$. Such a state contains
$\langle N \rangle = \sinh^2 r$ gravitons, so the effect is collective
rather than that of a single quantum. Highly squeezed gravitons therefore
sidestep, rather than violate, Dyson's argument~\cite{Dyson:2013hbl},
which concerns the detection of individual gravitons.

We note, however,
that enhanced noise alone could also be mimicked by a classical
{stochastic background; one sufficient nonclassicality witness would be}
{subvacuum noise in an accessible squeezed quadrature, whose ideal}
{single-mode rms fluctuation is $\sigma_0 e^{-r}$}
\cite{Carney:2023nzz}.
Significant enhancement of such quantum-gravitational effects, potentially improving their prospects for detection, may occur in systems where collective phenomena lead to the production of large numbers of squeezed graviton states. One such scenario, discussed in Refs.~\cite{Dorlis:2025zzz,Dorlis:2025amf,Dorlis:2026gth}, involves a rotating astrophysical black hole (BH) surrounded by superradiant clouds of massive axion-like particles~\cite{Detweiller,BritoCardoso}. Such a system, henceforth referred to as the DMSV model for brevity, could potentially produce up to $10^6 - 10^7$ correlated, squeezed gravitons~\cite{Dorlis:2025amf}. Under suitable conditions, these gravitons may give rise to gravitational-wave (GW) signals exhibiting non-classical properties, such as sub-Poissonian statistics and entanglement between polarization states. These features could also provide valuable insights into the underlying graviton production mechanism.
By bringing together concepts from quantum optics, particle physics, black hole physics, and GW astronomy, this scenario opens up a potentially new avenue for probing the quantum nature of gravity through collective effects, possibly overcoming some of the challenges highlighted by Dyson's argument~\cite{Dyson:2013hbl}.

The talk is organised as follows. We begin (\emph{cf.} Section \ref{sec:astromodel}) with a brief review of the astrophysical model and its main predictions. In Section \ref{sec:eft}, we introduce the basic theoretical framework, based on the effective field theory of weak gravity. This framework is sufficient for our purposes, as we focus on the production of squeezed graviton states
within the bulk of the superradiant axion cloud around a Kerr black hole of mass $M$, where
the background geometry is weakly curved. For the
dominant $2p$ axion state and axion mass $\mu_b$, the characteristic gravitational
{Bohr radius $r_{\rm B}$ (in terms of the Newton constant $G$) is}
\begin{equation}
{r_{\rm B}=\frac{1}{\alpha_\mu\mu_b}}
=\frac{GM}{\alpha_\mu^2},
\qquad
\alpha_\mu=GM\mu_b\ll1.
\end{equation}
The radial probability distribution peaks at
{$r_{\rm peak}=4r_{\rm B}$, while its mean radius is}
{$\langle r\rangle=5r_{\rm B}$. For the representative value}
$\alpha_\mu=0.1$, these correspond to
$r_{\rm peak}=400GM$ and $\langle r\rangle=500GM$,
compared with the Kerr outer-horizon radius
$GM\leq r_+\leq2GM$.

Thus the bulk of the cloud lies hundreds of
gravitational radii from the horizon, where
$GM/r\sim10^{-3}$--$10^{-2}$ and the spacetime
curvature is weak. This motivates the use of
approximately flat-spacetime graviton modes in
calculating the local pair-production interaction.
The Kerr geometry remains essential, however,
for determining the superradiant axion bound state
and for describing the subsequent propagation
of the emitted gravitational radiation~\cite{Dorlis:2025zzz,Dorlis:2025amf}. 
In Section \ref{sec:sqop}, we introduce the multimode squeezing operators and discuss the entanglement between the graviton polarization degrees of freedom. We also explain briefly how the properties of these quantum states depend on the underlying microscopic production mechanism. 
{We then turn (\emph{cf.} Sections \ref{sec:qgfeaturesGW} and \ref{sec:displop}) to the conditions under which sub-Poissonian statistics can arise in the GWs emitted by this astrophysical system. In particular, in Section \ref{sec:displop}, we examine the conditions under which displaced squeezed coherent graviton states produced by the axion cloud may exhibit such non-classical statistical properties.}
{In Section~\ref{sec:takagialternative}, we discuss the physical Takagi supermodes and coherent--squeezed mode matching. Finally, Section~\ref{sec:realisticint} considers gravitational covariances, interferometer observables and the prospects for realistic detection. }
In Appendix \ref{sec:appA}, we review some basic concepts and formalism concerning coherent quantum states in quantum optics. These provide particularly useful analogies with our astrophysical system in a considerably simpler setting. This pedagogical introduction is intended to give the non expert reader the necessary background to appreciate the more sophisticated concepts and formalism involved in the gravitational scenario. { 
In Appendix \ref{sec:appB}, we briefly argue that, although the Gaussian-state formalisms developed in Ref.~\cite{Hertzberg:2021rbl} and the DMSV astrophysical model~\cite{Dorlis:2025amf} are mathematically compatible, the numerical estimate derived in Ref.~\cite{Hertzberg:2021rbl} for the upper bound on the squeezing parameter cannot, at present, be directly applied to the DMSV case as a mode-independent bound on the corresponding Takagi spectrum. Hence, we are not able to use it to establish a robust observational upper bound on the axion-cloud lifetime. Establishing such a bound requires a more detailed analysis, left for a future work.} { Finally, in Appendix~\ref{sec:appendC}, we examine
graviton-pair production in the momentum region
$k\simeq 2\mu_b$, where coherent graviton emission is
resonant. Since the GR squeezing interaction satisfies
$k+k'\simeq 2\mu_b$, a graviton in this region must
be accompanied by a soft partner, $k'\simeq 0$.
This configuration differs from the dominant
squeezing channel, in which
$k\simeq k'\simeq\mu_b$ and the gravitons propagate
approximately in opposite directions
\cite{Dorlis:2025amf}.

Our preliminary estimates indicate that the
contribution of these soft-partner configurations
to the squeezed-graviton occupation is substantially
suppressed relative to the dominant GR channel.
Nevertheless, the coherent radiation may overlap
with squeezed modes in this region. Whether this
overlap is sufficient to produce sub-Poissonian
number statistics depends on the magnitude and
relative phase of the coherent displacement in the
relevant squeezed modes. Establishing such
statistics, and determining the associated
cross-polarisation correlations, requires a
quantitative calculation using the full
momentum- and helicity-dependent squeezing kernel.
}

\section{Review of an astrophysical source of squeezed gravitons}\label{sec:astromodel}

%\vspace{0.2cm}

\begin{figure}[ht]
    \centering
\includegraphics[width=0.6\linewidth]{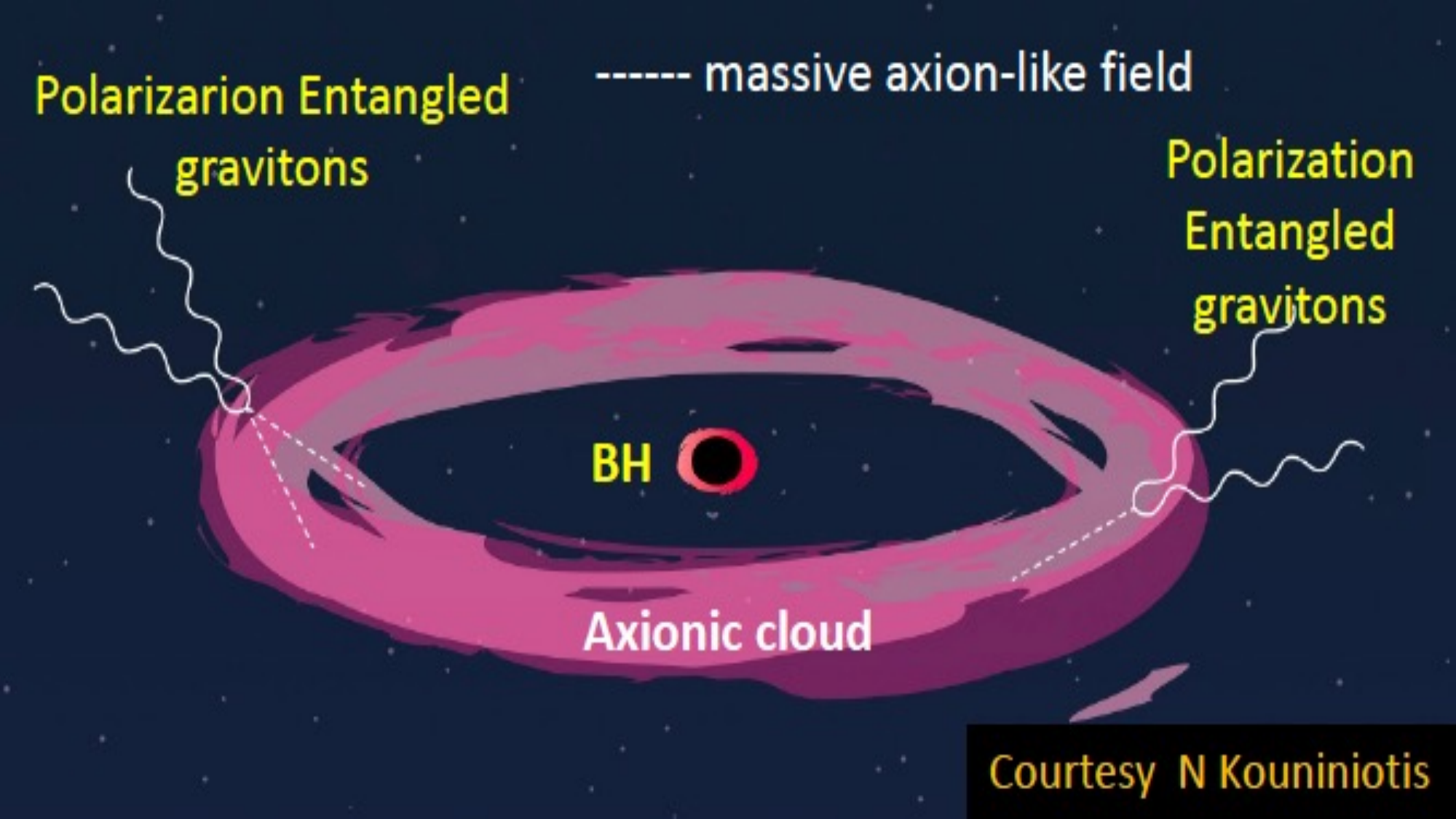}
    \caption{A rotating (astrophysical) black hole (central blob (BH)) surrounded by a cloud condensate of massive axion-like particles. The axion cloud  extends from the horizon to very large distances away from it;  nonetheless for our purposes it suffices to 
    restrict ourselves to distances far away from the horizon (pink coloured toroidal ring)~\cite{Dorlis:2025zzz,Dorlis:2025amf}, where the spacetime background can be taken to be Minkowski flat. The two processes of the production of pairs of squeezed entangled graviton states (wavy lines) are indicated: fusion of two axions (dashed lines), which is the dominant General-Relativity effect, and a decay of an axion, which is the result of the (subdominant) Chern-Simons anomalous term. Picture taken from \cite{Dorlis:2026gth}.}
    \label{fig:BHcloud}
\end{figure}

In Refs.~\cite{Dorlis:2025zzz,Dorlis:2025amf,Dorlis:2026gth}, hereafter referred to as  the DMSV model, a proposal was put forward for the potential detection of polarization-entangled squeezed graviton states produced by axion-like particle (ALP) interactions or decays within the superradiant~\cite{Detweiller,BritoCardoso} clouds of massive axions surrounding rotating (Kerr) astrophysical black holes (BH) (\emph{cf.} figure~\ref{fig:BHcloud}). Such systems are known to generate gravitational waves (GW)~\cite{Arvanitaki:2010sy,Yoshino:2013ofa,Arvanitaki:2014wva}.

When a spinning BH is surrounded by an ultralight boson, such as an axion, the bosonic field can extract rotational energy and angular momentum from the BH through a process known as superradiant instability~\cite{Detweiller,BritoCardoso}. The axions accumulate in gravitationally bound, hydrogen-like energy levels around the BH, forming a dense cloud often referred to as a \emph{gravitational atom}~\cite{Arvanitaki:2010sy}.
As the axion cloud evolves around the BH, it continuously emits quasi-monochromatic GW, \emph{i.e.}, long-lasting waves concentrated around a single frequency. It is important to emphasize that these axion clouds have a finite lifetime, $T$, and can be regarded as a kind of \emph{condensate} occupying the exterior region beyond the BH event horizon and extending to macroscopically large distances from it. The \emph{macroscopically large} number of axions in the cloud can act as a source of polarization-entangled squeezed graviton states~\cite{Dorlis:2025zzz,Dorlis:2025amf,Dorlis:2026gth}. This mechanism could give rise to \emph{enhanced} signals that reveal the quantum nature of the GW emitted by these astrophysical sources, potentially opening a novel avenue for detecting quantum effects in the gravitational interaction.

Our signals manifest as \emph{squeezed quantum noise} in the relevant interferometric detectors~\cite{Amelino-Camelia:1999vks,Parikh:2020nrd,Parikh:2020fhy,Parikh:2023zat}, thereby potentially  circumventing Dyson’s arguments~\cite{Dyson:2013hbl} against the detection of individual gravitons, according to which the Planck-scale sensitivity required for such a measurement would cause the detector to collapse into a black hole. Moreover, their sub-Poissonian statistics and polarization entanglement~\cite{Dorlis:2025zzz,Dorlis:2025amf,Dorlis:2026gth} constitute genuine quantum signatures, potentially addressing the criticism raised in Refs.~\cite{Carney:2023nzz,Carney:2024dsj} that such signals might be indistinguishable from classical GW effects, such as detector ``\emph{clicks}''.
Additionally, the enhancement of quantum-gravity signals arising from collective phenomena through the mechanism described above might facilitate their detection relative to more generic scenarios, particularly by exploiting advances in quantum technologies~\cite{Tobar:2023ksi,Shenderov:2024rup,Manikandan:2025hlz,Manikandan:2025dea}.

\section{The formalism: A weak-quantum-gravity  effective field theory}\label{sec:eft}
%\vspace{0.2cm}

In the exterior neighborhood of such BHs, deep inside the superradiant cloud and far away from the exterior horizon (\emph{cf.} pink-coloured regions in fig.~\ref{fig:BHcloud}), 
we assumed that quantum graviton-field excitations $h_{\mu\nu}(x)$ about a background spacetime, which for all practical purposes is taken to be 
approximately Minkowski $\eta_{\mu\nu}, \mu,\nu =0, \dots 3$,
are weak
\begin{align}\label{backgr}
    g_{\mu\nu}(x) = \eta_{\mu\nu} + \kappa \, h_{\mu\nu}\,, |\kappa \, h_{\mu\nu}(x) | \ll 1\,,
\end{align}
where $\kappa = \sqrt{8\pi \, \rm G} = M_{\rm Pl}^{-1}$ (in units $\hbar=c=1$) is the gravitational constant in (3+1)-dimensions, 
with  $M_{\rm Pl}{\rm} = 2.435 \times 10^{18}~{\rm GeV}$ the reduced Planck mass. 

The weak gravitational effective quantum field theory (EFT)~\cite{tHooft:1974toh,Donoghue:1994dn} is described by the Chern-Simons (CS) gravity~\cite{Jackiw:2003pm} action:\footnote{Our conventions and definitions used throughout this work are: signature of metric $(-, +,+,+ )$, Riemann Curvature tensor:
$R^\lambda_{\,\,\,\,\mu \nu \sigma} = \partial_\nu \, \Gamma^\lambda_{\,\,\mu\sigma} + \Gamma^\rho_{\,\, \mu\sigma} \, \Gamma^\lambda_{\,\, \rho\nu} - (\nu \leftrightarrow \sigma)$, Ricci tensor $R_{\mu\nu} = R^\lambda_{\,\,\,\,\mu \lambda \nu}$, and Ricci scalar $R_{\mu\nu}g^{\mu\nu}$. We also work in natural units $\hbar=c=1$.}: 
\begin{align}\label{CSgravaction}
S = \frac{1}{2\kappa^2} \int d^4x \, \sqrt{-g}\, \Big[R  - \frac{1}{2} \partial_\mu\, b\, \partial^\mu b - \frac{1}{2} \mu_b^2 \, b^2  \Big]
-\frac{A}{2}\,\int d^{4}x\sqrt{-g}\ \ b \, R_{\mu\nu\rho\sigma}\widetilde{R}^{\nu\mu\rho\sigma} \,
+ \dots \,,   
\end{align}
where $\widetilde{R}_{\mu\nu\rho\sigma}=\frac{1}{2}R_{\mu\nu\alpha\beta}\ \epsilon^{\alpha\beta}\!_{\rho\sigma}\ $ is the dual of the Riemann tensor $R_{\mu\nu\alpha\beta}$, with  $\epsilon_{\mu\nu\rho\sigma}$ the covariant Levi-Civita tensor, and the field $b(x)$ corresponds to an ALP of mass $\mu_b$. We stress that the Chern-Simons (CS) gravitational anomaly term (last term in the integrand of \eqref{CSgravaction}) is nontrivial in the presence of a rotating black-hole background, which thus acts as an axion source. The coefficient $A$ can be treated as a phenomenological parameter, but if the model is derived as a low-energy limit of strings, then~\cite{Duncan:1992vz}
\begin{equation}
\label{Adef}
A= 
  \frac{\sqrt{2}}{48}\, \frac{M_{\rm Pl}}{M_s^2} \,,
\end{equation}where $M_s$ is the string mass scale~\cite{str1}. 

In the context of the weak-graviton EFT \eqref{backgr}, upon appropriate gauge fixing in the Transverse-Traceless (TT) gauge~\cite{tHooft:1974toh,Donoghue:1994dn}, and restriction to at most quadratic corrections in the grsaviton perturbations, $h_{\mu\nu}$, one obtains from \eqref{CSgravaction}~\cite{Dorlis:2025amf}: 
\begin{align}
    S^{(1)}&= \frac{\kappa}{2}\int d^4x \ h_{ij}T^{ij}  \ ,  
    \label{cohhT} \\ 
    S^{(2)}&=  - \frac{\kappa^2}{2} \int d^4x \ h_{im}h^{m}_{\ j} \ \partial^i b\,\partial^j b \, , \label{hhbb}  \\
     S^{(2)}_{CS} & = -A\kappa^2\int d^4x \ b(x) \, \epsilon_{ijk} \ \Bigg( \partial_l\partial^k  h^j_m  \partial^m\dot{h}^{li}  +\ddot{h}^{li}\partial^k\dot{h}^j_l  
    -\partial_m\partial^kh^j_l\partial^m\dot{h}^{li}  \Bigg)   \,, \label{bhh}
\end{align}
where $T_{ij}$ is the matter $b$-axion field energy-momentum tensor, and the indices $i,j,k=1,2,3$ are spatial ones. The term $S^{(1)}$ produces coherent graviton states, which are close to being classical states, and therefore will have very suppressed quantum noise. On the other hand, the terms $S^{(2)}$ and $S^{(2)}_{CS}$ produce polarization-entangled (non-separable) squeezed graviton states; the 
$S^{(2)}$ lies within the GR framework and produces graviton squeezing through the fusion of two ALPs, 
while the trilinear interaction $S^{(2)}_{CS}$ describes the production of an entangled graviton state from the decay of an ALP. 
The latter term, arising from the CS gravitational anomaly, is beyond the GR framework, but as argued in \cite{Dorlis:2025amf}, the graviton squeezing it produces is several orders of magnitude weaker than the GR term $S^{(2)}$, for natural orders of magnitude of the parameters of the model and ALP masses. Both terms find analogues in quantum optics~\cite{Scully_Zubairy_1997}: the $S^{(2)}$ corresponds to the four-wave-mixing (FWM), where the role of the fusing axions in our GR case is played there by the ``pump'' photons, while the outcoming entangled graviton states find analogues in the signal and idler photons of the quantum optics situation, which are produced due to interactions of the pump photons with the non-linear crystal medium; the $S^{(2)}_{CS}$ corresponds to the spontaneous parametric down conversion (SPDC), where again the pump photon corresponds to the decaying ALP field, and the entangled gravitons with the signal and idler photons, again produced due to interactions of the pump photon with the non-linear crystal involved. It is important to note that in our gravitational case, the role of the non-linear medium is played by the superradiant cloud. Moreover, unlike electromagnetism, which is involved in the quantum optics case, the gravity is \emph{per se} a non-linear theory, so extra non-linearities are coming from it. 

\section{Multimode squeezing graviton operators \& polarisation entanglement}\label{sec:sqop}
%\vspace{0.2cm}

The relevant evolution operator for our gravitational system pertaining to the GR contributions ({\emph cf.} $S^{(2)}$ term in \eqref{hhbb}) has the form of a squeezing operator~\cite{Scully_Zubairy_1997,WallsMilburn2008,Agarwal_2012}
\begin{equation}
\label{Scattering_Multimode_Squeeze_GR}
    \widehat{S}^{(2)}_{\rm GR}=\exp\left[ \frac{1}{2}\sum_{I,J}\mathcal{G}^{(\rm GR)}_{IJ}\ \hat{\alpha}^\dagger_I\hat{\alpha}^\dagger_J -{\rm hermitian~conjugate} \right]  \, ,
\end{equation}
where $\hat{\alpha}_I^\dagger$ is the graviton creation operator, and the indices $I, J =(\lambda,\vec{k})$ denote the graviton states of helicity and three-momentum, respectively. 
For the rotating-black-hole-ALP system, this is the multimode squeezing operator familiar from quantum optics. The coefficient $\mathcal{G}^{(\rm GR)}_{IJ}$ plays the role of a mode-dependent squeezing amplitude and is proportional to the time integral of the interaction Hamiltonian. Thus, for sufficiently long interaction time, where energy conservation is a valid approximation, the mode-dependent squeezing amplitude reads,
\begin{align}\label{GRsqop}
\mathcal{G}^{(GR)}_{IJ}\sim -2\,i\,  \mathcal{F}^{(\rm GR)}_{IJ}\, T \,,
\end{align}
where $T$ is the axion-cloud lifetime,
\emph{i.e.} the period of its quasi-stationary phase, while diluting through classical (coherent) GWs and radiation.\footnote{We stress at this stage that the massive nature of the axions/ALPs is necessary for superradiance to occur~\cite{Detweiller,BritoCardoso}. Due to their massive character, the ALPs will also decay to radiation, as a result of the Abelian chiral gauge anomaly, which they couple to.} The quantity 
$ \mathcal{F}^{(GR)}_{IJ}$ denotes the mode correlation function.  For the $2p$ state, $\mathcal F^{(\rm GR)}_{IJ}$ has been calculated in \cite{Dorlis:2025amf}. {The single-graviton strain normalisations associated with the two outgoing graviton modes, of momenta $\vec k$ and $\vec k\,'$, respectively, are}
{
\begin{align}\label{gracvstrain}
f_k = \frac{\kappa}{\sqrt{2V\Omega_k}}, \qquad 
f_{k'} = \frac{\kappa}{\sqrt{2V\Omega_{k'}}}\,,
\end{align}
}
{where $V$ is the auxiliary quantisation volume and $\Omega_k$, $\Omega_{k'}$ are the respective graviton frequencies ($\Omega_k=k$, $\Omega_{k'}=k'$ for massless gravitons).  Their product $f_k f_{k'}$ enters the pair-production kernel because the GR squeezing interaction is quadratic in the graviton field.}

The GR squeezing kernel has the form
\begin{align}
 \mathcal G^{\GR}_{IJ}(T)
 &=-2iT\, \mathcal F^{\GR}_{IJ}\sinc\left[\frac{T}{2}(k+k'-2\omega_{2p})\right],
 \label{eq:physicalG}\\
 \mathcal F^{\GR}_{IJ}
 &=\frac{N_{2p}f_k f_{k'}}{4\mu_b}\,
 e_{im}^{(\lambda)}(\hat\kvec)e_{mj}^{(\lambda')}(\hat\kvec')
 \mcI_{ij}(\kvec+\kvec')\,,
\label{eq:physicalF}
 \\
 \mcI_{ij}(\kvec+\kvec') &=
    \int d^3\vec{x}\,
    e^{-i\,(\vec{k} + \vec{k}^\prime)\cdot\vec{x}}\,
    \partial_i\Psi_{2p}(\vec{x})
    \, \partial_j\Psi_{2p}(\vec{x}).
    \label{eq:Iij}
\end{align}
{Here $N_{2p}$ is the occupation of the dominant axion $2p$ bound state, $\omega_{2p}$ is its oscillation frequency (approximately $\mu_b$ in the nonrelativistic regime), and $k=|\kvec|$, $k'=|\kvec'|$, }
$e_{ij}^{(\lambda)}$, $i,j=1,2,3$, are the (spatial components of the) graviton polarisation tensor, corresponding to  polarisations $\lambda=L({\rm eft}),R({\rm ight})$,\footnote{In terms of standard $+$, $\times$ GW polarisations, one defines the $e_{ij}^{L,R}$ as follows:
\begin{equation}
  \left [ e_{ij}^{(R)}(\kvec)\right]=\frac{1}{\sqrt{2}}\left( \left[e^{(+)}_{ij}(\kvec)\right]+ i \left[e^{(\times)}_{ij}(\kvec) \right] \right)=\left[ e_{ij}^{(L)}(\kvec)\right]^\dagger
\label{helicitybasis}\,,
\end{equation}  
in the notation of \cite{Dorlis:2025amf}.
} 
For a $2p$ axion-cloud state, 
the wavefunction is given by~\cite{Detweiller,BritoCardoso,Dorlis:2025amf}:
\begin{equation}
\label{eq:Psi2p}
    \Psi_{2p}(\vec{x})
    =
    \frac{1}{8\sqrt{\pi}}
{    \frac{r}{r_{\rm B}^{5/2}}}
{    e^{-r/(2r_{\rm B})}}
    e^{i\varphi}\sin\theta,
\end{equation}
where $r = \sqrt{|\vec x \cdot \vec x|}$ is the radial distance from the BH centre, and 
$
{    r_{\rm B}}
    =
{    \left(\alpha_\mu\mu_b\right)^{-1}}$
is the ``gravitational-atom'' Bohr radius.

{Because the axion cloud contains a macroscopic number of particles produced through superradiance, the $2p$-level occupation $N_{2p}$ can be extremely large. The complex symmetric GR squeezing kernel admits an
Autonne-Takagi factorisation
$\mathcal G^{(\rm GR)}=U\operatorname{diag}(r_\alpha)U^T$,
where $U$ is unitary and the $r_\alpha\geq0$ are its
Takagi singular values. Each $r_\alpha$ measures the
squeezing strength of one orthonormal collective graviton
mode; their construction is described in
Section~\ref{sec:takagialternative}.

Consequently, the overall strength of the GR-induced
squeezing kernel may be characterised by its
Hilbert-Schmidt norm,
\begin{equation}\label{Ngrsq}
r_{\rm tot}^2
\equiv
\sum_{IJ}|\mathcal G_{IJ}^{(\rm GR)}|^2
=
\sum_\alpha r_\alpha^2
\lesssim
2.5\times10^{-15}(\mu_b T),
\end{equation}
where $r_\alpha$ are the non-negative Takagi singular
values of the squeezing kernel. Thus $r_{\rm tot}$
measures the combined squeezing strength of all
supermodes and must not be identified with the
squeezing parameter of any individual mode.

For a representative duration~\cite{Dorlis:2025amf} $\mu_b T=10^{16}$,
the quoted bound gives $r_{\rm tot}\lesssim5$.
Determining the individual squeezing parameters
$r_\alpha$, and hence the total squeezed-graviton
occupation
$N_{\rm sq}=\sum_\alpha\sinh^2r_\alpha$,
requires the Takagi decomposition of the physical
momentum- and helicity-dependent kernel. This implies that the axion-cloud system can  generate gravitational radiation }
with up to 
\begin{align}\label{eq:sqcorrgrav}
N_{\rm sq}^{\rm max} \sim 
10^6 - 10^7\,
\end{align}
correlated squeezed gravitons; this is many orders of 
magnitude larger than estimates based on single-graviton processes and enhances significantly the prospects of detection in future interferometers. However polarisation-entangled measurements appear at present not feasible within  available technology.

 As argued in \cite{Dorlis:2025amf}, the non-observation of graviton squeezing by current interferometers (such as LIGO-Virgo-KARGA~\cite{LIGOScientific:2016aoc,McCuller:2021mbn}) would imply, on account of the aforementioned astrophysical mechanism for the production of multimode squeezed graviton states, an upper bound on the pertinent squeezing parameters, and thus, on account of \eqref{Ngrsq}, on $T$. 
{Accepting, for the sake of argument, the existence of an upper limit on a suitably normalised single-mode squeezing parameter}
\begin{align}\label{boundsqpar}
r < 41\,,
\end{align}
as employed in \cite{Hertzberg:2021rbl} for single-mode squeezing, which, however, may not characterize our multimode-graviton case { (\emph{cf.} Appendix~\ref{sec:appB})}, one obtains that the current exclusion lower bound on $T$ lies at 
\begin{align}\label{Texc}
T > 6.7 \times 10^{17}\, \mu_b^{-1}\,,
\end{align} 
with $\tau_s$ being the characteristic time scale over which superradiance is efficient~\cite{BritoCardoso}. For 
$\mu_b \, \tau_s \sim 2.4 \times 10^9 $, we obtain $T > 2.8 \times 10^8\, \tau_s$ for the excluded range.\footnote{{ We note that, for the benchmark axion mass $\mu_b = {\mathcal O}(10^{-12})~{\rm eV}$, the cloud-lifetime bound in Eq.~\eqref{Texc}, within the scenario considered in \cite{Dorlis:2025amf}, would correspond to stellar-mass black holes, with masses comparable to those of black holes detected through GW observations.}}

In \cite{Carney:2023nzz} (see also \cite{Carney:2024dsj}), it has been argued that the detection of squeezed graviton states in interferometers~\cite{Parikh:2020fhy,Parikh:2020nrd,singlegrav}, such as LIGO~\cite{LIGOScientific:2016aoc}, which detect GW potentially containing macroscopic numbers of gravitons,\footnote{\label{GWnograv} If $n_g$ denotes the density of gravitons, then, in a de Broglie (dB) three-volume, $\lambda_{\rm dB}^3$, where $\lambda_{\rm dB}$ is the dB wavelength, 
there are~\cite{Carney:2023nzz} 
$n_g \, \lambda^3_{\rm dB} = \frac{\pi\, h^2\, M_{\rm Pl}^2}{2\, f^2} \simeq 
10^{35}\, \Big(\frac{h}{10^{-22}}\Big)^2\, \Big(\frac{1~kHz}{f}\Big)^2$, gravitons, 
where $f$ is the characteristic frequency of the GW (benchmarked in the characteristic frequency range of LIGO), and $h$ is the GW strain $h = \delta L/L$, for an interferometer of length $L$).} might be indistinguishable from classical gravitational waves. So this poses the immediate question how we can unambiguously detect quantum features of GW, by exploring further the aforementioned enhancement of quantum effects in our astrophysical black-hole-superradiant-axion-cloud systems.

It has been shown in \cite{Dorlis:2025zzz,Dorlis:2025amf,Dorlis:2026gth} that, for the characteristic $2p$ axion quantum state of the system, 
the 
dominant contributions to $\mathcal G_{IJ}^{(GR)}$ come from modes with momentum amplitudes of order $k \simeq k^\prime \simeq \mu_b$, and the 
generated entangled graviton pairs acquire ($L,R$) polarization entanglement,
with the opposite polarization correlations being enhanced. 
This implies that the 
cross-polarization (Einstein-Podolsky-Rosen (EPR)~\cite{epr} type) correlations of the entangled graviton states are approximately symmetric under the $L \leftrightarrow R$ interchange, 
\begin{align}\label{symmGR}
\vert \Psi_{GR}\rangle \approx \frac{1}{2}\, \mathcal{G}^{(GR)}_{(R,\vec{k})(L,\vec{k}^\prime)} \left(\vert RL\rangle+ \vert LR\rangle \right)\,.
\end{align}

In contrast, the CS contribution to graviton squeezing, which is generated by the decay of an ALP into a pair of gravitons within the weak-gravity EFT framework~\cite{Dorlis:2025amf}, gives rise to quantum pair correlations that are antisymmetric under the exchange of the graviton polarization states. Specifically, the resulting state can be written as \begin{align}\label{antisymm1CS} \vert \Psi_{CS}\rangle = \frac{1}{2} \mathcal{G}^{(CS)}{(R,\vec{k})(L,\vec{k}^\prime)} \left(\vert RL\rangle - \vert LR\rangle \right), \end{align} Alternatively, when both gravitons have the same projection along the axis of BH and cloud rotation, the state takes the form \begin{align}\label{antisymm2CS} \vert \Psi_{CS}\rangle = \frac{1}{2}\mathcal{G}^{(CS)}_{(L,\vec{k})(L,\vec{k}^\prime)}\left(\vert LL\rangle - \vert RR\rangle \right),. \end{align}

The entanglement feature of the produced squeezed states, is an unambiguous quantum feature, and, on account of the macroscopic number of such states, one could hope that, in principle,this can lead to observable signatures. Unfortunately, however, such polarisation measurements are not feasible within the current technology.

\section{Graviton Noise Statistics \& quantum features in GW}\label{sec:qgfeaturesGW}
%\vspace{0.2cm}

Nonetheless, there may be other ways to detect quantum signatures of GW within the above setup, by exploiting graviton noise~\cite{Parikh:2020nrd,Parikh:2020fhy}.
In an attempt to address the objections, and find loopholes in the arguments, of  \cite{Carney:2023nzz,Carney:2024dsj}.
 We shall study in more detail the various types of noise statistics of the quantum graviton states in our astrophysical system, and explore further their consequences for the detectability of quantum signatures in GW. 
There can be various types of statistics depending on whether the variance of the clicks in a detector these states may produce is less, equal, or larger than the mean. 

To quantify this, we first note that the statistical properties of gravitons can be characterized through the graviton number operator 

\begin{equation}
N=a^\dagger a,
\end{equation}where $a^\dagger$ and $a$ are graviton creation and annihilation operators.

A useful measure of number fluctuations is the Fano factor, originally used in particle physics to identify noise in ion detectors~\cite{Fano:1947zz}:
\begin{equation}
F= \frac{\langle N^2\rangle - \langle N \rangle^2}{\langle N\rangle} 
\equiv
\frac{\langle (\Delta N)^2\rangle}{\langle N\rangle}.
\end{equation}
The graviton statistics are classified as follows:

\begin{itemize}
\item {$F=1$: Poissonian statistics (number variance equals mean),}
\item {$F<1$: Sub-Poissonian statistics (number variance is smaller than mean),}
\item {$F>1$: Super-Poissonian statistics (number variance exceeds mean).}
\end{itemize} 
Sub-Poissonian statistics indicate suppressed number fluctuations relative to a coherent state and are generally regarded as a signature of non-classical behavior.

 A
complementary hierarchy, which we shall use in our subsequent discussion, is provided by the Hong--Mandel criterion
\cite{Hong1985-vm}, which tests whether even central moments of a
field quadrature fall below their vacuum-state values. Establishing
these criteria for gravitational radiation requires identifying the
collective graviton modes in which squeezing and coherent displacement
overlap.

Sub-Poisson statistics behaviour is exhibited by the so-called displaced squeezed states (DSS) or, simply, squeezed coherent states (SCS). 
To illustrate our arguments, we consider, in the next subsection \ref{sec:hongmendel}, the oversimplified case of two-mode entangled DSCS, which 
captures the essence of our multimode states of the DMSV  astrophysical model~\cite{Dorlis:2025zzz,Dorlis:2025amf,Dorlis:2026gth}, as we discuss in section \ref{sec:displop}. For the general reader, the connection of displaced squeezed state with sub-Poissonian statistics is even more clearly demonstrated 
in the oversimplified case of single-mode quantum states, which is discussed in 
Appendix \ref{sec:appA}.

\subsection{Hong--Mandel squeezing in displaced two-mode states}\label{sec:hongmendel}

%\vspace{0.2cm}
Consider two bosonic graviton modes $a,b$ in the state
\begin{equation}
|\Psi\rangle
=
D_a(\alpha_a)D_b(\alpha_b)S_2(\zeta)|0,0\rangle,
\qquad
\zeta=re^{i\theta},
\end{equation}
where $r\geq 0$ is the squeezing strength and $\theta$ is the
squeezing phase. Introducing the symmetric and antisymmetric
collective modes
$
A=\frac{a+b}{\sqrt{2}},
\qquad
B=\frac{a-b}{\sqrt{2}}$,
diagonalizes the two-mode squeezing operation into independent
single-mode squeezers. The corresponding displacement amplitudes are
$\beta_A=\frac{\alpha_a+\alpha_b}{\sqrt{2}},
\quad
\beta_B=\frac{\alpha_a-\alpha_b}{\sqrt{2}}$. The original state therefore factorizes into displaced squeezed
states of $A$ and $B$, with squeezing parameters $\zeta$ and
$-\zeta$, respectively.

For the collective quadrature
\begin{equation}
X_A(\phi)=Ae^{-i\phi}+A^\dagger e^{i\phi},
\end{equation}
the coherent-state variance is unity and the $2m$-th central moment
is $(2m-1)!!$. The variance in the displaced squeezed state is
\begin{equation}
V_A(\phi)
=
\cosh(2r)-\sinh(2r)\cos(2\phi-\theta).
\end{equation}

Since the state is Gaussian, all even central moments follow from
this variance:
\begin{equation}
\langle(\Delta X_A)^{2m}\rangle
=
(2m-1)!!\,V_A(\phi)^m.
\end{equation}

Consequently, the Hong--Mandel ratio~\cite{Hong1985-vm} is
\begin{equation}
\mathcal{R}_{2m}(\phi)
=
\frac{\langle(\Delta X_A)^{2m}\rangle}{(2m-1)!!}
=
V_A(\phi)^m.
\end{equation}

Higher-order squeezing occurs when
$\mathcal{R}_{2m}<1$, which, for this Gaussian state, is equivalent
to ordinary quadrature squeezing, $V_A<1$. At the optimal phase
$2\phi-\theta=0$ modulo $2\pi$,
\begin{equation}
V_A^{\min}=e^{-2r},
\qquad
\mathcal{R}_{2m}^{\min}=e^{-2mr}.
\end{equation}

Thus every nonzero squeezing strength produces Hong--Mandel squeezing
at all even orders. The antisymmetric mode $B$ has the same minimum
variance, attained at a quadrature phase shifted by $\pi/2$.

This effect is intrinsically collective: tracing over one original
mode leaves the other in a displaced thermal state with variance
$\cosh(2r)>1$. The reduced modes therefore do not exhibit this
quadrature squeezing individually.

Importantly, displacement changes the quadrature mean but not its
central moments. Hong--Mandel squeezing can consequently exist even
for a squeezed vacuum, whereas sub-Poissonian number statistics
generally require an appropriately phased coherent displacement.

\subsection{Takagi supermodes of the multimode graviton state}\label{sec:takagi}

%\vspace{0.2cm}

{As we have discussed above, the DMSV graviton state~\cite{Dorlis:2025amf} is multimode, with helicity and momentum labels $I=(\lambda,\vec{k})$; here $a_I$ denotes the same free graviton annihilation operator called $\hat\alpha_I$ in Section~\ref{sec:sqop}. Its quadratic interaction is}
characterized by a complex symmetric pair-production kernel
$\mathcal{G}_{IJ}$. A Takagi decomposition \cite{Takagi1933} gives
\begin{equation}
\mathcal{G}_{IJ}
=
\sum_\alpha U_{I\alpha}\zeta_\alpha U_{J\alpha},
\qquad
\zeta_\alpha=r_\alpha e^{i\theta_\alpha},
\end{equation}
{where $U$ is unitary and $r_\alpha\geq0$. Here the complex coefficients $\zeta_\alpha$ are a phase-dressed Takagi convention: in the standard Autonne--Takagi convention they are real and nonnegative, and the phases $\theta_\alpha$ are instead absorbed into the mode functions. All phase-dependent observables below use the same convention. Defining the supermode operators}
\begin{equation}
c_\alpha=\sum_I U^*_{I\alpha}a_I,
\end{equation}
the multimode squeezing operation factorizes into independent
single-mode squeezing operations. Including the coherent displacement
yields
\begin{equation}
|\Psi\rangle
=
\bigotimes_\alpha
D_\alpha(\beta_\alpha)S_\alpha(\zeta_\alpha)|0\rangle,
\qquad
\beta_\alpha=\sum_I U^*_{I\alpha}\gamma_I.
\end{equation}

{Here $\gamma_I$ denotes the coherent amplitude generated by the linear gravitational coupling; it is the quantity denoted by $\mathcal G_I^D$ in the explicit source calculation of Section~\ref{sec:cohgravdmsv}.}

Each Takagi channel has its own Hong--Mandel hierarchy:
\begin{equation}
V_\alpha(\phi)
=
\cosh(2r_\alpha)
-
\sinh(2r_\alpha)\cos(2\phi-\theta_\alpha),
\end{equation}
and
\begin{equation}
\mathcal{R}_{2m,\min}^{(\alpha)}
=
e^{-2mr_\alpha}.
\end{equation}

The total squeezed occupation is
\begin{equation}
N_{\rm sq}=\sum_\alpha\sinh^2 r_\alpha,
\end{equation}
not $\sinh^2 r_{\rm tot}$, where
$r_{\rm tot}^2=\sum_\alpha r_\alpha^2$ is merely the squared
Hilbert--Schmidt norm of the kernel. The squeezing and occupation
relevant to nonclassicality must therefore be evaluated channel by
channel.

For $N_\alpha=c_\alpha^\dagger c_\alpha$, the mean occupation and
Fano factor are
\begin{equation}
\langle N_\alpha\rangle
=
|\beta_\alpha|^2+\sinh^2 r_\alpha,
\end{equation}
\begin{equation}
F_\alpha
=
\frac{
|\beta_\alpha|^2V_\alpha(\varphi_\alpha)
+
2\bar{n}_\alpha(1+\bar{n}_\alpha)
}{
|\beta_\alpha|^2+\bar{n}_\alpha
},
\qquad
\bar{n}_\alpha=\sinh^2 r_\alpha,
\end{equation}
where
$\beta_\alpha=|\beta_\alpha|e^{i\varphi_\alpha}$ and
$V_\alpha(\varphi_\alpha)$ denotes the quadrature variance evaluated
at the displacement phase.

The exact sub-Poissonian condition ($F_\alpha < 1$)
is
\begin{equation}
V_\alpha(\varphi_\alpha)<1,
\qquad
|\beta_\alpha|^2
>
\frac{
\bar{n}_\alpha(2\bar{n}_\alpha+1)
}{
1-V_\alpha(\varphi_\alpha)
}.
\end{equation}

At optimal phase alignment,
\begin{align}\label{phasecond}
2\varphi_\alpha-\theta_\alpha=0 \quad {\rm mod} ~2\pi\,, 
\end{align}
this becomes
\begin{equation}\label{ampllarge}
|\beta_\alpha|^2
>
\frac{
\sinh^2 r_\alpha
\left(2\sinh^2 r_\alpha+1\right)
}{
1-e^{-2r_\alpha}
}.
\end{equation}

For large squeezing, the threshold is approximately
\begin{equation}
|\beta_\alpha|^2\gtrsim 2\bar{n}_\alpha^2.
\end{equation}

Hence a large total coherent occupation is not sufficient by
itself: the displacement must overlap strongly enough with a
squeezed Takagi channel and have the appropriate phase.

\subsection{Helicity structure and an analytically tractable kernel}\label{sec:helicity}

%\vspace{0.2cm}

To illustrate the role of polarization, consider the synthetic
kernel
\begin{equation}
\mathcal{G}_{\lambda\vec{k},\lambda'\vec{k}'}
=
\mathcal{G}_0
\mathcal{K}_{\vec{k}\vec{k}'}
\Pi_{\lambda\lambda'},
\qquad
\lambda=R,L,
\end{equation}
{where $\mathcal G_0$ is the overall complex kernel amplitude, $\mathcal{K}$ describes momentum correlations and $\Pi$ is a symmetric helicity matrix. Separate Takagi decompositions of these}
factors generate momentum--helicity supermodes labelled by $(n,s)$,
with
\begin{equation}
r_{ns}=|\mathcal{G}_0|\kappa_n\pi_s,
\qquad
\theta_{ns}
=
\arg\mathcal{G}_0+\vartheta_n+\chi_s.
\end{equation}

{Here $\kappa_n,\pi_s\geq0$ denote the singular-value magnitudes of the momentum and helicity factors, and $\vartheta_n,\chi_s$ denote the phases assigned to their diagonal coefficients in the selected phase convention. Standard Takagi singular values themselves are nonnegative.}

For a purely opposite-helicity GR-like kernel,
\begin{equation}
\Pi_{\rm GR}
=
\eta_X e^{i\chi_X}
\begin{pmatrix}
0 & 1\\
1 & 0
\end{pmatrix},
\end{equation}
{where $\eta_X\geq0$ is the opposite-helicity coupling magnitude and $\chi_X$ its phase, the helicity superchannels are proportional to $R+L$ and $R-L$.}
They have equal squeezing strengths but phases differing by $\pi$,
and hence orthogonal squeezed quadratures. A chiral deformation with
unequal diagonal helicity amplitudes rotates these superchannels.
The projected coherent amplitude then depends on the overlap of the
source polarization with the relevant helicity superchannel.

A useful explicit model takes the momentum kernel to be Gaussian:
\begin{equation}
\mathcal{K}(\vec{k},\vec{k}')
=
\mathcal{N}_3
{e^{-A_{\rm G}(\vec{k}^{\,2}+\vec{k}'^{\,2})}
{+B_{\rm G}\vec{k}\cdot\vec{k}'}.}
\end{equation}

{Here $\mathcal N_3$ is a fixed overall normalisation, and $A_{\rm G}$ and $B_{\rm G}$ are real inverse-squared-momentum parameters (unrelated to the Chern--Simons coupling $A$ in Section~\ref{sec:eft}). For $A_{\rm G}>0$ and $|B_{\rm G}|<2A_{\rm G}$, the Mehler expansion diagonalizes the kernel in three-dimensional Hermite functions $\Psi_{\vec n}(\vec k;\sigma)$, with}
\begin{equation}
{\sigma^2=\frac{1}{\sqrt{4A_{\rm G}^2-B_{\rm G}^2}},\qquad}
{q=\frac{B_{\rm G}}{2A_{\rm G}+\sqrt{4A_{\rm G}^2-B_{\rm G}^2}},}
{\qquad |q|<1.}
\end{equation}
{The multi-index $\vec n=(n_x,n_y,n_z)$ consists of nonnegative integers, with $|\vec n|=n_x+n_y+n_z$. Its Takagi values have the}
geometric form
\begin{equation}
\Lambda_{\vec{n}}\propto q^{|\vec{n}|},
\qquad
|q|<1,
\end{equation}
so that
\begin{equation}
r_{\vec{n}s}=r_{0s}|q|^{|\vec{n}|}.
\end{equation}
{Here $r_{0s}=r_{\vec 0s}$ is the leading squeezing strength in helicity channel $s$, including the normalisation and helicity coupling; it is distinct from the gravitational Bohr radius $r_{\rm B}$.}

The lowest Hermite modes therefore dominate when $|q|$ is
appreciably below unity; as $|q|$ approaches unity, more momentum
supermodes contribute. This construction is a tractable model for
identifying the dominant channels, not a substitute for the full
microscopic DMSV kernel.

\subsection{Projected displacement and the sub-Poissonian criterion}\label{sec:protectedsPS} 

%\vspace{0.2cm}

Assume a factorized coherent profile
\begin{equation}
\gamma_\lambda(\vec{k})
=
\sqrt{N_{\rm coh}}\,\xi_\lambda g(\vec{k}),
\end{equation}
{where $N_{\rm coh}=\sum_\lambda\int d^3k\,|\gamma_\lambda(\vec k)|^2$ is the total coherent occupation and the profiles obey $\sum_\lambda|\xi_\lambda|^2=1$ and $\int d^3k\,|g(\vec k)|^2=1$. The displacement projected onto a Hermite--helicity Takagi}
channel is
\begin{equation}
\beta_{\vec{n}s}
=
\sqrt{N_{\rm coh}}\,\Xi_s\mathcal{I}_{\vec{n}},
\end{equation}
{where $W_{\lambda s}$ is the unitary matrix of helicity supermodes used to diagonalise $\Pi$ (in the selected phase convention), and}
\begin{equation}
\Xi_s=\sum_\lambda W^*_{\lambda s}\xi_\lambda,
\qquad
\mathcal{I}_{\vec{n}}
=
\int d^3k\,
\Psi_{\vec{n}}^*(\vec{k};\sigma)g(\vec{k}).
\end{equation}

Thus
\begin{equation}
|\beta_{\vec{n}s}|^2
=
N_{\rm coh}|\Xi_s|^2|\mathcal{I}_{\vec{n}}|^2.
\end{equation}

Both helicity and momentum matching are essential. For normalized
Gaussian profiles with widths $\sigma,\Delta$ and relative momentum
offset $\vec{k}_c$, the lowest-mode overlap satisfies
\begin{equation}
|\mathcal{I}_{\vec{0}}|^2
=
\left(
\frac{2\sigma\Delta}{\sigma^2+\Delta^2}
\right)^3
e^{-|\vec{k}_c|^2/(\sigma^2+\Delta^2)}.
\end{equation}

It approaches unity when the widths match and the momentum offset
vanishes.

Combining the projection with the exact, phase-aligned Fano criterion
gives the central result:
\begin{equation}
N_{\rm coh}|\Xi_s|^2|\mathcal{I}_{\vec{0}}|^2
>
\frac{
\sinh^2 r_{\vec{0}s}
\left(2\sinh^2 r_{\vec{0}s}+1\right)
}{
1-e^{-2r_{\vec{0}s}}
}.
\end{equation}

For large channel occupation, the right-hand side is approximately
$2\bar{n}_{\vec{0}s}^{\,2}$.

As an illustrative benchmark, take~\cite{Dyson:2013hbl,Carney:2023nzz} (\emph{cf.} footnote \ref{GWnograv})
\begin{equation}     \Ncoh^{(\lambda^3)}
    =
    n_g V_{\rm coh}
    =
    \frac{\pi}{2}
    \frac{h^2}{f^2}\, \Mpl^2 \sim10^{35}-10^{37}\,,
    \label{eq:N_GW_local}
\end{equation}
representative of the coherent
graviton occupation considered in a LIGO-like GW detector-motivated estimate~\cite{LIGOScientific:2016aoc,McCuller:2021mbn,Carney:2023nzz}, with $V_{\rm coh} = \lambda_{\rm dB}^3 = f^{-3}$, $f = \mathcal O(200)~{\rm Hz}$ the characteristic GW frequency of the detector, $h \sim 10^{-21}$ is the strain,
and a dominant squeezed-channel occupation
$\bar{n}_{\vec{0}s}\sim10^6-10^7$. The approximate threshold is
$2\bar{n}_{\vec{0}s}^{\,2}\sim10^{12}-10^{14}$. The required
squared overlap fraction is therefore of order
$10^{-25}-10^{-21}$, depending on the benchmark values. Under these
assumptions, the threshold can be satisfied even for a very small
overlap. 

This numerical conclusion remains conditional on the
assumed coherent occupation, channel-specific squeezing, and phase
alignment; it is not a detector-level prediction.
For an actual detector collecting several independent channels, the
measured Fano factor is the occupation-weighted average of their
individual Fano factors. Unsqueezed, poorly aligned, or weakly
displaced channels can dilute the nonclassical signal. Similarly,
detected quadrature squeezing requires a collective measurement mode
whose variance remains below unity.

In the next section we proceed to estimate the number of coherent gravitons produced in the astrophysical set up of the DMSV model~\cite{Dorlis:2025zzz,Dorlis:2025amf,Dorlis:2026gth}, which as we shall show is much larger than the aforementioned coherent-graviton occupation number \eqref{eq:N_GW_local}.

\section{Coherent, and displaced squeezed (coherent) graviton states in the DMSV model}\label{sec:displop}

%\vspace{0.2cm} 

{ In this section, we briefly review the formalism describing coherent, squeezed-vacuum, and squeezed-coherent states of gravitons in the DMSV astrophysical model~\cite{Dorlis:2025amf}.}

\subsection{Coherent graviton modes in the DMSV model}\label{sec:cohgravdmsv}

We commence our discussion by remarking that the term linear in the gravitational perturbation in the effective gravitational action 
\eqref{CSgravaction}~\cite{Dorlis:2025amf},
\begin{equation}\label{firstoredergrqav}
    \mathcal{L}_{I}^{(1)}
    =
    \frac{\kappa}{2}h_{ij}T^{ij},
\end{equation}
where $T^{ij}$ is the stress tensor of the axion matter,
acts as a classical source for the gravitational field. Upon quantization,
this interaction generates a multimode displacement operator and therefore
a multimode coherent state of gravitons. The Hamiltonian reads, 
\begin{equation}
    H^{(1)}_{I}=-\frac{\kappa}{2}\int d^3x h_{ij}\partial^ib\partial^jb\ ,
\end{equation}
which produces an evolution operator of the form
\begin{equation}
    \hat{S}^{(1)}
    =
    \prod_{\lambda,\vec{k}}
    \hat{D}({\mathcal G}^D_{\lambda,\vec{k}}),
\end{equation}
{where $\lambda = L,R$ denotes the polarization (Left=$L$, Right= $R$), and the displacement operator is:\footnote{Our displacement convention is unitary: its exponent is anti-Hermitian, of the form $\gamma a^\dagger-\gamma^*a$. A change of phase convention may relabel $\gamma$, but cannot replace the minus sign by a plus sign between two mutually adjoint terms. The coherent occupation depends on $|\gamma|^2$.}}
\begin{equation}
    \hat{D}({\mathcal G}^D_{\lambda,\vec{k}})
    =
    \exp\left[
        {\mathcal G}^D_{\lambda,\vec{k}}
        \hat{\alpha}_{\lambda,\vec{k}}^\dagger
        -
        {\mathcal G}_{\lambda,\vec{k}}^{D\,\star}\,
        \hat{\alpha}_{\lambda,\vec{k}}
    \right].
\end{equation}

The coherent parameter 
${\mathcal G}^D_{\lambda,\vec{k}}$
{for each mode $(\lambda,\vec k)$ is determined by the source stress-energy tensor:}
\begin{equation}
    {\mathcal G}^D_{\lambda,\vec{k}}
    =i
    \frac{f_k}{2}
    \int dt\,
    e^{i\Omega_k t}
    e_{ij}^{(\lambda)}(\vec{k})
    \int d^3\vec{x}\,
    e^{-i\vec{k}\cdot\vec{x}}\,
    T^{ij}(t,\vec{x})\,.
    \label{eq:xi-general}
\end{equation}
Physical observables must of course
be independent of $V$; this cancellation will be demonstrated explicitly
below, when we retain the continuum limit .

On taking the dominant axion-cloud mode to be in the $2p$ state \eqref{eq:Psi2p}, ~\cite{Dorlis:2025amf}, 
considering the traceless condition for the gravitational
perturbation, and applying the rotating-wave approximation (RWA), the
coherent parameter \eqref{eq:xi-general} becomes~\cite{Dorlis:2025amf}
\begin{align}
\label{eq:xi-2p}
    {\mathcal G}^D_{\lambda,\vec{k}}
    &=i
    \frac{f_k\Ntwo}{4\mu_b}
    \int dt\,
    e^{i(\Omega_k-2\omega_{2p})t}
    e_{ij}^{(\lambda)}(\vec{k})
    \int d^3\vec{x}\,
    e^{-i\vec{k}\cdot\vec{x}}
    \partial^i\Psi_{2p}(\vec{x})
    \partial^j\Psi_{2p}(\vec{x}) \nonumber \\
    &=i
    \frac{f_k\Ntwo}{4\mu_b}
    e_{ij}^{(\lambda)}(\vec{k})
    {\mathcal I}^{ij}(\vec{k})
    \int dt\,
    e^{i(\Omega_k-2\omega_{2p})t}
    \,,
\end{align}
where we used \eqref{eq:Iij}.
The reader should notice that the expression \eqref{eq:xi-2p} contains only one polarization tensor $e_{ij}^{(\lambda)}(\vec{k})$, because the vertex contains only one graviton (coherent) rather than two, as in the squeezed state~\cite{Dorlis:2025amf}.

For an interaction lasting a finite time $T$, one has~\cite{Dorlis:2025amf}
$
    \int_{-T/2}^{T/2}dt\,
    e^{i(\Omega_k-2\omega_{2p})t}
    =
    T\,
    \operatorname{sinc}
    \left[
        (\Omega_k-2\omega_{2p})\frac{T}{2}
    \right]$,
where
$
    \operatorname{sinc}(x)
    =
    \frac{\sin x}{x}$.
This implies,
\begin{equation}
\label{eq:xi-general-I}
    {\mathcal G}^D_{\lambda,\vec{k}}
    =i
    \frac{f_k\Ntwo T}{4\mu_b}
    e_{ij}^{(\lambda)}(\vec{k})\,
    {\mathcal I}^{ij}(\vec{k})\,
    \operatorname{sinc}
    \left[
        (\Omega_k-2\omega_{2p})\frac{T}{2}
    \right]\,.
\end{equation}
{ Equation \eqref{eq:xi-general-I} shows that
the coherent production channel is resonant when
\begin{equation}
\boxed{
\Omega_k=2\omega_{2p}\simeq2\mu_b.
}
\label{eq:single_graviton_resonance}
\end{equation}
For massless gravitons, this becomes
\begin{equation}
k\simeq2\mu_b.
\end{equation}

Thus, the coherent radiation is concentrated around
a single-graviton energy of approximately twice the
axion mass.

By contrast, as follows from \eqref{eq:physicalG},\eqref{eq:physicalF} and \eqref{eq:Iij}, the squeezing resonance, 
corresponding to the annihilation of two axions into
two gravitons,
is 
\begin{equation}
\boxed{
\Omega_k+\Omega_{k'}
=
2\omega_{2p}
\simeq2\mu_b.
}
\label{eq:two_graviton_resonance}
\end{equation}
This will be relevant when we construct squeezed coherent graviton states in  subsection \ref{sec:finalresdisplsq}, below.}

At present, we notice that the total number of emitted coherent gravitons is
\begin{equation}
\label{eq:Ncoh-def}
    \langle N\rangle_{\rm coh}
    =
    \sum_{\lambda,\vec{k}}
    |{\mathcal G}^D_{\lambda,\vec{k}}|^2,
\end{equation}
which, on account of \eqref{eq:xi-general-I}, yields:
\begin{align}
\langle N\rangle_{\rm coh}
= 
\frac{\kappa^2 N_{2p}^2T^2}
{32\,\mu_b^2\,V} 
\sum_{\vec k,\lambda}
\frac{1}{\Omega_k}
\left|
e_{ij}^{(\lambda)}(\vec k)\,
{\mathcal I}^{ij}(\vec k)
\right|^2 \, 
\operatorname{sinc}^2
\left[
(\Omega_k-2\omega_{2p})\frac{T}{2}
\right].
\end{align}

In the continuum limit, $
    \sum_{\vec{k}}
    \longrightarrow
    \frac{V}{(2\pi)^3}
    \int d^3k$,
this number becomes independent of the quantization volume $V$, as required for consistency:
\begin{equation}
\begin{split}
    \boxed{
    \langle N\rangle_{\rm coh}
    =
    \frac{\kappa^2\Ntwo^2T^2}
    {32(2\pi)^3\mu_b^2}
    \sum_\lambda
    \int
    \frac{d^3k}{\Omega_k}
    \left|
        e_{ij}^{(\lambda)}(\vec{k})
        {\mathcal I}^{ij}(\vec{k})
    \right|^2
    \operatorname{sinc}^2
    \left[
        (\Omega_k-2\omega_{2p})\frac{T}{2}
    \right]\,,
    }
    \label{eq:Ncoh-exact}
\end{split}
\end{equation}
which is the preferred expression for a complete numerical calculation.
Calculating the contraction for each polarization, we obtain { (in spherical polar coordinates for the momentum vector $(k, \theta, \varphi)$)}, 
\begin{align}\label{eIs}
 & e_{ij}^{(R)}(\hat{k}) \, {\mathcal I}^{ij}(\vec{k})=\frac{1}{\sqrt{2}}\left[-\frac{3\pi}{512}\alpha_\mu^7+\frac{1}{64}\alpha_\mu^8+\mathcal{O}\left(\alpha_\mu^{10}\right)\right]\sin^4\left(\frac{\theta}{2}\right)e^{2i\varphi}\mu_b^2 \nonumber \\
&e_{ij}^{(L)}(\hat{k})\, {\mathcal I}^{ij}(\vec{k})=\frac{1}{\sqrt{2}}\left[-\frac{3\pi}{512}\alpha_\mu^7+\frac{1}{64}\alpha_\mu^8+\mathcal{O}\left(\alpha_\mu^{10}\right)\right]\cos^4\left(\frac{\theta}{2}\right)e^{2i\varphi}\mu_b^2\,,
\end{align}
{ The right- and left-handed polarization contractions have different angular dependences.
In particular, the right-handed contribution vanishes
at $\theta=0$, while the left-handed contribution
vanishes at $\theta=\pi$.

Below we  give an order of magnitude estimate for the average number of coherent graviton states. It is convenient to introduce the common perturbative
prefactor
\begin{equation}
A(\alpha_\mu)
=
\alpha_\mu^7
\left(
-\frac{3\pi}{512}
+\frac{\alpha_\mu}{64}
\right).
\label{eq:Aalpha-factorized}
\end{equation}
{For the benchmark value~\cite{Dorlis:2025amf} $\alpha_\mu = GM\mu_b = 0.1$, this factor assumes the value}
\begin{equation}
A(\alpha_\mu)
\simeq
- \alpha_\mu^7
\left(
1.8408\times10^{-2}
-
1.5625\times10^{-2}\alpha_\mu
\right) \simeq
-1.6845\times10^{-9}.
\label{eq:A-numerical_abs}
\end{equation}
Since the angular factors in \eqref{eIs} are bounded by unity, 
the corresponding upper bounds are
\begin{equation}
\left|
e_{ij}^{(\lambda)}(\hat{k})
\mathcal{I}^{ij}(\vec{k})
\right|
\lesssim
1.19\times10^{-9}\mu_b^2,
\qquad \lambda=R,L.
\label{eq:bound01}
\end{equation}
{For $\alpha_\mu = 0.136$, one obtains a larger upper bound}
\begin{align}\label{10minus8}
\left|
e_{ij}^{(\lambda)}(\hat{k})
\mathcal{I}^{ij}(\vec{k})
\right|
{\lesssim 10^{-8}\mu_b^2}
\end{align}
For illustrative purposes, in what follows, We adopt the value 
$\alpha_\mu = 0.136$ as a representative value of the dimensionless gravitational-atom coupling in the astrophysical set up of \cite{Dorlis:2025amf}. This choice is consistent with the nonrelativistic regime, $\alpha_\mu \ll 1$, assumed in that work. The value is sufficiently small to provide a perturbative hierarchy in the numerical estimate of the quantity $\left|
e_{ij}^{(\lambda)}(\hat{k})
\mathcal{I}^{ij}(\vec{k})
\right|$. Below we shall saturate the upper bound \eqref{10minus8},
\begin{equation}
\label{eq:I-estimate}
    \left|e_{ij}^{(\lambda)}(\vec{k})\,
    {\mathcal I}^{ij}(\vec{k})\right| 
    \sim
    10^{-8}\mu_b^2.
\end{equation}}

The factor $10^{-8}$ should be regarded as an estimate of the
TT-projected Fourier overlap- (rather than as a universal constant for
all momenta and polarizations). The exact calculation requires retaining
the full momentum and angular dependence of ${\mathcal I}^{ij}(\vec{k})$, which is left for a future work.  Using the approximation \eqref{eq:I-estimate}, we obtain from \eqref{eq:Ncoh-exact}:
\begin{equation}
\begin{split}
    \langle N\rangle_{\rm coh}
    & \simeq 
    \frac{10^{-16}\Ntwo^2\kappa^2\mu_b^2T^2}
    {32(2\pi)^3}
    \sum_\lambda
    \int d^3k\,
    \frac{1}{\Omega_k}
    \operatorname{sinc}^2
    \left[
        (\Omega_k-2\omega_{2p})\frac{T}{2}
    \right]\,.
\end{split}
\label{eq:Ncoh-continuum}
\end{equation}
For gravitons,
$    \Omega_k=k$, and, therefore,
$
    d^3k
    =
    k^2dk\,d\Omega$,
and $
    \frac{d^3k}{\Omega_k}
    =
    k\,dk\,d\Omega$.
If the estimate in Eq.~\eqref{eq:I-estimate} is treated as independent
of direction and polarization, and the two graviton helicities are
summed, then
$
    \sum_\lambda\int d\Omega
    =
    2(4\pi)
    =
    8\pi$. Equation~\eqref{eq:Ncoh-continuum} therefore becomes
\begin{equation}
\begin{split}
    \langle N\rangle_{\rm coh}
    \simeq
    \frac{10^{-16}\Ntwo^2\kappa^2\mu_b^2T^2}
    {32(2\pi)^3}
    (8\pi)
    \int_0^\infty dk\,k\,
    \operatorname{sinc}^2
    \left[
        (k-2\omega_{2p})\frac{T}{2}
    \right].
\end{split}
\label{eq:Ncoh-k}
\end{equation}

For a long interaction time,
$\omega_{2p}\,T\gg1$, 
the sinc-squared function becomes sharply peaked around
\begin{align}\label{peak}
    k=2\omega_{2p}.
\end{align}
Using
$
    \int_{-\infty}^{+\infty}dx\,
    \operatorname{sinc}^2x
    =
    \pi,
$
one obtains $
    \int_0^\infty dk\,k\,
    \operatorname{sinc}^2
    \left[
        (k-2\omega_{2p})\frac{T}{2}
    \right]
    \simeq
    \frac{2\pi(2\omega_{2p})}{T}$.
Substituting this into Eq.~\eqref{eq:Ncoh-k}, yields
\begin{equation}
    \langle N\rangle_{\rm coh}
    \simeq
    \frac{10^{-16}\kappa^2}{8\pi}
    \Ntwo^2
    \mu_b^2\omega_{2p}T.
    \label{eq:Ncoh-kappa}
\end{equation}

For the nonrelativistic axion bound state,
\begin{equation}\label{ome2pmub}
    \omega_{2p}\simeq\mu_b,
\end{equation}
where $\mu_b$ is the mass of the axions $b$ in the notation of~\cite{Dorlis:2025amf},
so that
\begin{equation}
    \boxed{
    \langle N\rangle_{\rm coh}
    \simeq
    \frac{10^{-16}\kappa^2}{8\pi}
    \Ntwo^2
    \mu_b^3T = \frac{10^{-16}}{8\pi}
    \Ntwo^2
    \left(
        \frac{\mu_b}{M_{\rm Pl}}
    \right)^2
    (\mu_bT).
    }
    \label{eq:Ncoh-main}
\end{equation}
where $M_{\rm Pl}$ is 
the reduced
Planck mass. This is the central result obtained using the estimate \eqref{eq:I-estimate}
for the Fourier-overlap estimate. 

It is useful to emphasize the structure:
\begin{equation}
    \langle N\rangle_{\rm coh}
    \propto
    \Ntwo^2
    \left(\frac{\mu_b}{M_{\rm Pl}}\right)^2
    (\mu_bT).
\end{equation}
The quadratic dependence on the cloud occupation reflects the fact that
the coherent amplitude is proportional to $\Ntwo$, while the graviton
number is proportional to the squared amplitude.

%\vspace{0.2cm} 
\paragraph*{Maximum axion-occupation number}

The maximum occupation quoted in the analysis of \cite{Dorlis:2025amf} is estimarted as:
\begin{equation}
\label{eq:N2pmax}
    \Ntwo^{\rm max}
    \sim
    10^{74}
    \left(
{        \frac{\Delta a_\star}{0.1}}
    \right)
    \left(
{        \frac{M}{M_\odot}}
    \right)^2\,
\end{equation}
{where $a_\star\equiv J/(GM^2)$ is the dimensionless Kerr spin, $J$ is the black-hole angular momentum, and $\Delta a_\star$ denotes its change during cloud growth. }
{For the benchmarks~\cite{Dorlis:2025amf}
$
    {\Delta a_\star \sim 0.1 }$, and ${\alpha_\mu \sim 0.136}$,
one may write
\begin{align}\label{Nspmacbench}
    \Ntwo
    \left(
        \frac{\mu_b}{M_{\rm Pl}}
    \right)^2
    \sim 10^{-3} \, \alpha_\mu^2 \sim 
    10^{-5}\,.
    \end{align}}
Eq.~\eqref{eq:Ncoh-main} can consequently be rewritten as
\begin{equation}
\begin{split}
    \langle N\rangle_{\rm coh}
    =
    10^{-16}
    \Ntwo
    \left[
        \Ntwo
        \left(
            \frac{\mu_b}{M_{\rm Pl}}
        \right)^2
    \right]
    (\mu_bT)
\sim
    10^{-21}
    \Ntwo
    (\mu_bT).
\end{split}
\end{equation}

At maximum cloud occupation,
\begin{equation}
    \boxed{
    \langle N\rangle_{\rm coh}^{\rm max}
    \sim
    10^{53}
    \left(
{        \frac{\Delta a_\star}{0.1}}
    \right)
    \left(
{        \frac{M}{M_\odot}}
    \right)^2
    (\mu_bT).
    }
    \label{eq:Ncoh-max-general}
\end{equation}

Moreover, for the long-lived cloud considered in \cite{Dorlis:2025amf}, one may use the
characteristic cloud lifetime
$T\simeq\tau_{\rm cloud},$ where $\tau_{\rm cloud}$ is the characteristic time scale for which super-radiance is effective.

{For the benchmark $\alpha_\mu\simeq {\mathcal O}(0.1)$, the dimensionless duration is of}
order~\cite{porto_scales,Dorlis:2025amf}
\begin{equation}
    \mu_b\tau_{\rm cloud} \simeq \mu_b\, T
    \sim
    10^{16}.
\end{equation}

Inserting this estimate into Eq.~\eqref{eq:Ncoh-max-general} gives
\begin{equation}
    \langle N\rangle_{\rm coh}^{\rm max}
    \sim
    10^{69}
    \left(
{        \frac{\Delta a_\star}{0.1}}
    \right)
    \left(
{        \frac{M}{M_\odot}}
    \right)^2.
    \label{eq:Ncoh-1e69}
\end{equation}
For example,
for $
{M=1\,M_\odot}$
we obtain    $\langle N\rangle_{\rm coh}
    \sim10^{69}$,
    while for
{    $M=10^5M_\odot $}
we have $
    \langle N\rangle_{\rm coh}
    \sim10^{79}$,
provided the same benchmark assumptions are retained.

These values should be regarded as order-of-magnitude estimates. In
particular, the $10^{-8}$ Fourier-overlap estimate and the treatment of
the angular and polarization dependence introduce potentially important
uncertainties.
Nevertheless, it becomes clear from 
\eqref{eq:Ncoh-1e69}
that the sub-Poissonian criterion \eqref{eq:number_flux} in the Takagi decomposition of the (displaced) squeezed coherent graviton states in the GW from our astrophysical source \cite{Dorlis:2025zzz,Dorlis:2025amf,Dorlis:2026gth} is comfortably satisfied.

We conclude this subsection by recalling, for completeness, the scalings for the various quantum-graviton-state contributions to the average number of graviton quanta as functions of the axion occupation number $N_{2p}$~\cite{Dorlis:2025amf}, which plays a decisive role in determining their relative importance.

The dominant coherent contribution, generated by the linear graviton interaction with the ALP stress tensor \eqref{cohhT}, scales with $N_{2p}$ as (\emph{cf.} \eqref{eq:Ncoh-main}):
\begin{equation}\label{cohscaling}
    \langle \Ncoh \rangle \propto \Ntwo^2,
\end{equation}
because the coherent amplitude is proportional to the macroscopic
source occupation $\Ntwo$.

The GR-induced squeezing contribution generated by the quadratic
graviton interaction \eqref{hhbb} scales as (\emph{cf.} Eq.~\eqref{eq:physicalG}, \eqref{eq:physicalF})~\cite{Dorlis:2025amf} 
\begin{align}\label{grscaling}
\langle N \rangle_{\rm sq}^{\rm GR} \propto  |\mathcal G^{\rm GR}|^2 \propto \Ntwo^2
\end{align}
and represents genuine pair correlations in the
quantum gravitational field, symmetric in the respective polarizations of the entangled gravitons, see Eq.~\eqref{symmGR}. As discussed above, despite the common $N_{2p}^2$ scaling of \eqref{cohscaling} and \eqref{grscaling}, 
the coherent contribution remains much larger than the GR-induced squeezed contribution
$\langle N_{\rm coh}\rangle \gg \langle N_{\rm sq}^{\rm GR} \rangle$.

The corresponding CS-induced graviton occupation number, on the other hand, generated by the linear-ALP interaction  \eqref{bhh}, which - as already mentioned - is subleading to the GR-induced effect, $\langle N_{\rm sq}^{\rm CS} \rangle \ll \langle N_{\rm sq}^{\rm GR}\rangle $, 
scales as~\cite{Dorlis:2025amf}:
\begin{align}\label{CSscaling}
\langle N \rangle_{\rm sq}^{\rm CS} \propto  |{\mathcal G}^{\rm CS}|^2 \propto \Ntwo \,.
\end{align} 
{ The results in \eqref{grscaling} and \eqref{CSscaling} reflect the collective nature of the squeezed states in the DMSV astrophysical model~\cite{Dorlis:2025amf}, leading to a significant  enhancement over scenarios involving individual quantum gravitons, owing to the macroscopically large occupation number $N_{2p}$ of the ALP cloud.}

% ============================================================
\subsection{The (displaced) squeezed coherent state}\label{sec:finalresdisplsq}
% ============================================================

To recapitulate, when both interactions \eqref{cohhT}, \eqref{hhbb}, are retained, 
the quantum multimode-graviton state may be written
schematically as
\begin{equation}
    \boxed{
    \ket{\Psi}
    =
    \hat D(\boldsymbol{{\mathcal G}^D})
    \hat S^{(2)}(\mathcal G)
    \ket{0}.
    }
    \label{eq:DSstate}
\end{equation}
For the multimode problem the corresponding expression involves the
displacement vector $\boldsymbol{{\mathcal G}^D}$ 
\eqref{eq:xi-2p} (and  \eqref{eq:xi-general-I}), and the squeezing matrix $\mathcal G_{IJ}$ \eqref{Scattering_Multimode_Squeeze_GR} (and \eqref{eq:physicalG}, \eqref{eq:physicalG}, 
\eqref{eq:Iij}).\footnote{The ordering in Eq.~(\ref{eq:DSstate}) is physically
meaningful.
The rightmost operator acts first, so that
$
\hat D(\boldsymbol{\mathcal G}^{D})
\hat S_{\GR}^{(2)}|0\rangle
$
describes squeezing followed by displacement.
In general,
$\hat D(\boldsymbol{\mathcal G}^{D})
\hat S_{\GR}^{(2)}
\neq
\hat S_{\GR}^{(2)}
\hat D(\boldsymbol{\mathcal G}^{D}).$ If the two interactions operate simultaneously, the
complete evolution operator is instead
\begin{equation}
\hat U(T)=
\mathcal T\exp\left[
-i\int_0^Tdt\,
\left(
\hat H_I^{(1)}(t)+\hat H_I^{(2)}(t)
\right)
\right].
\label{eq:full_evolution}
\end{equation}
Since the Hamiltonian is at most quadratic in the
graviton operators, this evolution is Gaussian and
can be factorized as
\begin{equation}
\hat U(T)
=
e^{i\varphi}
\hat D(\boldsymbol{\alpha}_{\mathrm{eff}})
\hat S(\mathcal G_{\mathrm{eff}}).
\label{eq:exact_gaussian}
\end{equation}
The effective parameters include the effects of
time ordering and the commutators between the
linear and quadratic interactions.
At leading order in the weak-graviton expansion,
the factorized approximation in
Eq.~(\ref{eq:DSstate}) is appropriate, provided
the independently calculated displacement and
squeezing kernels are used consistently.} 

{ It is important to stress that the two operators in \eqref{eq:DSstate} act on the same graviton Hilbert
space, but their mode labels have different physical
meanings, as discussed previously, see \eqref{eq:single_graviton_resonance}, \eqref{eq:two_graviton_resonance}.  Explicitly, the displacement vector is
\begin{equation}
\boxed{
\boldsymbol{\mathcal G}^{D}
=
\left\{
\mathcal G_{\lambda,\mathbf k}^{D}
:
\Omega_k\simeq2\mu_b
\right\}.
}
\label{eq:displacement_sector}
\end{equation}

The squeezing matrix is
\begin{equation}
\boxed{
\mathcal G_{IJ}^{\GR}
=
\left\{
\mathcal G_{\lambda\lambda'}^{\GR}
(\mathbf k,\mathbf k')
:
\Omega_k+\Omega_{k'}\simeq2\mu_b
\right\}.
}
\label{eq:squeezing_sector}
\end{equation}
The displacement operator is thus labelled by one
outgoing graviton momentum and polarization, whereas
the squeezing operator is labelled by two outgoing
graviton momenta and polarizations. 
Importantly, there is no requirement that the
displacement modes coincide with either member of
the dominant squeezed pairs. The two resonance conditions are different between the two channels. For example, two gravitons with equal energies
$\Omega_k=\Omega_{k'}=\mu_b$ are resonant in the
squeezing channel, but are not individually resonant
in the displacement channel.
This distinction does not mean that coherent production
is non-resonant. It means that the coherent and squeezed
channels are resonant in different regions of graviton
momentum space.

The displacement and squeezing channels involve
different Fourier components of the same axion-cloud
stress distribution.
For coherent production,
$\mathbf q_D=\mathbf k,
$
where $\mathbf k$ is the momentum of the single outgoing
graviton. For squeezing, on the other hand, 
$
\mathbf q_S=\mathbf k+\mathbf k'$,
where $\mathbf k$ and $\mathbf k'$ are the momenta
of the two outgoing gravitons. 
Consequently, the amplitudes ${\mathcal I}^{ij}$
in the respective cases, read
\begin{equation}
\begin{aligned}
\mathcal I_D^{ij}(\mathbf k)
=
\int d^3x\,
e^{-i\mathbf k\cdot\mathbf x}
\partial_i\Psi_{2p}\partial_j\Psi_{2p}, \qquad 
\mathcal I_S^{ij}(\mathbf k,\mathbf k')
=
\int d^3x\,
e^{-i(\mathbf k+\mathbf k')\cdot\mathbf x}
\partial_i\Psi_{2p}\partial_j\Psi_{2p}.
\end{aligned}
\label{eq:two_form_factors}
\end{equation}
{{ In the idealised limit of disjoint spectral supports, squeezing acts trivially on the strongly coherently occupied modes and the coherent displacement acts trivially on the dominant squeezed modes. The state then factorises into coherent and squeezed-vacuum sectors, with Poissonian and super-Poissonian number statistics, respectively. For a spatially localised cloud of finite duration, however, the supports need not be exactly disjoint. Neither operator is generally the identity on the full graviton Hilbert space.}}

However, an important point is that the axion cloud is \emph{spatially
localized}. Translational invariance is therefore absent,
and neither Fourier transform is generally proportional
to a Dirac delta function.
In particular, one should not impose the plane-wave
momentum-conservation condition
$
\mathbf k=\mathbf p_1+\mathbf p_2$
for two individually sharp axion momenta.
The axions occupy a gravitationally bound state with a
nontrivial momentum distribution. The Fourier transforms in
Eq.~(\ref{eq:two_form_factors}) encode the momentum
dependence arising from the spatial structure of the
axion cloud. A separate effect of the finite cloud
lifetime $T$ is to broaden the energy-conservation
resonance, as discussed in
Section~\ref{sec:sqop}. Although the absence of
observed graviton-squeezing signatures has motivated
phenomenological constraints on the squeezing
parameters and, consequently, on $T$
\cite{Hertzberg:2021rbl,Dorlis:2025amf},
the applicability of these constraints to the
multimode gravitational state produced by the axion
cloud remains conditional on the detector response
{and the observable squeezing correlations. { The state in Eq.~\eqref{eq:DSstate} can therefore have a small but nonzero overlap between coherent and squeezed channels. Its magnitude must be calculated from the finite-time kernels; the displacement vector itself is not an operator, and the entire state need not be suppressed.}

{Such states can exhibit sub-Poissonian statistics, when the amplitude of the coherent displacement is large and its relative phase with respect to the squeezing is appropriate, as discussed in section~\ref{sec:takagi} (see, \emph{e.g.} \eqref{phasecond}, \eqref{ampllarge}), and Appendix~\ref{sec:appA}. These states may therefore be relevant to the potential detection of quantum features in the GWs emitted by the astrophysical system described by the DMSV model~\cite{Dorlis:2025amf}. Quantitative coherent--squeezed mode matching requires evaluation of the full finite-time source kernels. A calculation of the complete simultaneous evolution would additionally need to retain time-ordering corrections~\cite{Dorlis:2025amf}.}

{ 
{In Appendix \ref{sec:appendC}, we provide only a rough, qualitative estimate, illustrating that the squeezed-graviton occupation within the coherently resonant soft-partner sector of Eq.~\eqref{eq:DSstate} is suppressed relative to the dominant squeezed-vacuum contribution considered in \cite{Dorlis:2025amf}, for the resonant channel \eqref{eq:squeezing_sector}. }
{To this end, we note that a would-be common soft-partner configuration of the two resonance conditions \eqref{eq:displacement_sector} and \eqref{eq:squeezing_sector} is given by \begin{equation} k=2\mu_b,\quad k'=\frac{\epsilon}{T}, \qquad 0 < \epsilon < 1\,, \label{eq:softchannel} \end{equation} for a finite axion-cloud lifetime, $T < \infty$. The finite cloud lifetime is set by its physical evolution, depletion and radiation. Separately, the non-observation of identified squeezing signals has motivated a conditional phenomenological estimate~\cite{Hertzberg:2021rbl,Dorlis:2025amf}; it does not itself determine the lifetime without detector-specific covariance matching (see Appendix~\ref{sec:appB}). We refer the reader, however, to Appendix \ref{sec:appB} for a discussion of the limitations of this latter assumption.}

{For clarity, define $X\equiv\mu_b T$, and let $N_{\rm soft}^{\rm bin}$ be the estimated squeezed-graviton occupation with a soft partner $0<k'<1/T$. Introduce the dimensionless finite-time bin function}
\begin{equation}
{\mathcal F_{\rm soft}(X,\alpha_\mu)}
{\equiv\int_0^1d\epsilon\,\epsilon\,}
{\sinc^2\!\left(\frac{\epsilon}{2}+\frac{\alpha_\mu^2X}{8}\right),}
{\qquad \epsilon=k'T.}
\label{eq:softbin_firstuse}
\end{equation}
{As explained in Appendix~\ref{sec:appendC}, the angularly integrated estimate within the isotropic approximation is given by Eq.~\eqref{eq:NsoftNumerical}, \emph{i.e.}:}
\begin{equation}
N_{\rm soft}^{\rm bin}
\simeq
3.1\times10^{-18}\,
{\mathcal F_{\rm soft}(X,0.1)}
\left(\frac{\mu_b}{M_{\rm Pl}}\right)^4
N_{2p}^{\,2}\,, 
\label{eq:NsoftNumerical2}
\end{equation}
{where $X=\mu_b T$ and $\mathcal F_{\rm soft}(X,\alpha_\mu)$ are defined in Eq.~\eqref{eq:softbin_firstuse} (and evaluated in Appendix~\ref{sec:appendC}) and obey the inequality}
\begin{align}\label{ineqFcal}
{ \mathcal F_{\rm soft}(X,0.1)}
\leq  3.2\times10^5 \, X^{-2}
\end{align}
due to mathematical properties of the ${\rm sinc}(x)$ function.
Eqs.~ \eqref{eq:NsoftNumerical2} and \eqref{ineqFcal}, then, 
imply
an upper bound on $N_{\rm soft}^{\rm bin}$:
\begin{equation}
N_{\rm soft}^{\rm bin}
\lesssim
9.9\times10^{-13}\, N_{2p}^{\,2} \,
\left(\frac{\mu_b}{M_{\rm Pl}}\right)^4
 (\mu_b \, T)^{-2}\,, 
\label{eq:NsoftNumerical2bound}
\end{equation}
{Evaluating the illustrative estimate at the \emph{endpoint} $X=6.7\times10^{17}$ of the conditional phenomenological lifetime range \eqref{Texc} (equivalently, Eq.~\eqref{eq:phenoconstrX}), and using the benchmark in Eq.~\eqref{Nspmacbench}~\cite{Dorlis:2025amf,Hertzberg:2021rbl}, gives}
\begin{equation}
\boxed{
N_{\rm soft}^{\rm bin}
\lesssim
2.2 \times10^{-48}\, N_{2p}^{\,2} \,
\left(\frac{\mu_b}{M_{\rm Pl}}\right)^4 \simeq 2.2\times 10^{-58}\,,
}
\label{eq:NsoftNumerical2phenobound}
\end{equation}
{where the last equality uses Eq.~\eqref{Nspmacbench}. This numerical limit is conditional on the selected endpoint value of $X$; an upper bound on $X$ does not give the same upper bound on the soft occupation at every shorter lifetime. }

Although the isotropic approximation is not justified for a rotating black-hole cloud, as in the DMSV model~\cite{Dorlis:2025amf}, it nevertheless suffices for our purposes, namely, to illustrate the extreme suppression \eqref{eq:NsoftNumerical2phenobound} of this contribution relative to the corresponding graviton occupation number in the squeezed-vacuum case studied in \cite{Dorlis:2025amf}, given in Eq.~\eqref{eq:sqcorrgrav}.
A more accurate calculation would require the complete
hydrogenic $2p$ overlap, the full transverse-traceless
polarization contractions, and the explicit integrations
over both solid angles.
Accordingly, the numerical results should be regarded
as illustrative isotropic estimates rather than precise
predictions.

\paragraph{Observational prospects.} Although the non-vacuum squeezed-coherent graviton population associated with the simultaneously resonant soft-graviton displacement channel is extremely small, with an estimated occupation number
$N_{\rm soft} \lesssim 10^{-58}$,
this result does not necessarily preclude the possibility of detecting nonclassical features of the gravitational radiation produced by axion clouds. In particular, the occupation number characterizes the efficiency of this specific momentum channel and should not be interpreted as a general bound on the nonclassical properties of the full multimode graviton state.

An interesting possibility is that nonclassical signatures may be encoded in anomalous correlations, rather than directly in the graviton occupation number. In particular, the relevant quantity is the two-mode anomalous correlator between different graviton polarisations, L and R, \begin{equation} \mathcal A_{\bm k L\bm k' R} \equiv \langle a_{\bm k, L}a_{\bm k', R}\rangle, \end{equation} which, in the weak-squeezing regime, is linear in the squeezing amplitude, whereas the corresponding squeezed-graviton occupation is quadratic in it. Such correlations probe the coherence of graviton-pair production and may therefore contain information that is not captured by measurements of the mean occupation number alone. Their possible manifestation in phase-sensitive gravitational-wave strain correlation functions, particularly in combination with the coherent displacement generated by the linear interaction, merits further investigation.

It should be emphasized, however, that the linear dependence of the anomalous correlator on the squeezing amplitude does not by itself imply an enhanced observational signal. Its contribution to measurable gravitational-wave strain correlations must be assessed together with the detector response, the relevant mode overlap, and the instrumental noise.

Furthermore, the suppression \eqref{eq:NsoftNumerical2phenobound} 
in the simultaneous-resonance soft channel is partly associated with the limited phase space available to the soft graviton partner in a finite-lifetime axion cloud. It does not, however, exclude contributions from other momentum sectors. In particular, finite-momentum configurations, which play an important role in the GR-induced multimode squeezing mechanism, obey different resonance and overlap conditions and may lead to a different interplay between coherent displacement and squeezing. A comprehensive assessment of the resulting graviton number statistics therefore requires a multimode analysis of the displacement and squeezing kernels, retaining their relative phases and projections onto the squeezing eigenmodes. Such an analysis could establish whether appreciable non-vacuum populations and sub-Poissonian graviton statistics can arise in momentum sectors not constrained by the suppression of the soft channel.

Thus, although the extremely small value of $N_{\rm soft}$ \eqref{eq:NsoftNumerical2phenobound}  makes direct observational signatures of this particular channel highly challenging, it should not be regarded as ruling out nonclassical (sub-Poissonian) graviton statistics in the radiation emitted by axion clouds. 
The identification of the relevant momentum channels, the calculation of their number statistics and anomalous correlations, and the assessment of their detectability with realistic GW interferometers are left for future work. In Sections \ref{sec:takagialternative} and \ref{sec:realisticint} below,
we briefly outline, as a prelude to this analysis, the general strategy and the challenges involved in translating the results characterising our astrophysical system~\cite{Dorlis:2025amf} into physical observables of an interferometer.

\paragraph*{Mean Graviton Number} 
We next point out that, as discussed in section \ref{sec:qgfeaturesGW} and Appendix \ref{sec:appA}, the squeezed coherent state contains both a nonzero
coherent amplitude and nontrivial quantum correlations.
Using the standard displacement identity,
\begin{equation}
\hat D^\dagger(\boldsymbol{\mathcal G}^{D})
\hat\alpha_I
\hat D(\boldsymbol{\mathcal G}^{D})
=
\hat\alpha_I+\mathcal G_I^D,
\end{equation}
we obtain
\begin{equation}
\langle\hat\alpha_I\rangle
=
\mathcal G_I^D.
\label{eq:mean_alpha}
\end{equation}

The connected anomalous two-point function is
\begin{align}
\langle\hat\alpha_I\hat\alpha_J\rangle
-
\langle\hat\alpha_I\rangle
\langle\hat\alpha_J\rangle
=
\langle0|
\hat S_{\GR}^{(2)\dagger}
\hat\alpha_I\hat\alpha_J
\hat S_{\GR}^{(2)}
|0\rangle.
\label{eq:connected_correlation}
\end{align}

Thus, the coherent displacement determines the
one-point function, whereas the squeezing determines
the connected quantum correlations.

{To express the total occupation number, introduce Bogoliubov matrices $\mathsf U^{\rm B}$ and $\mathsf V^{\rm B}$, distinct from the Takagi unitary $U$, through the transformation}
\begin{equation}
\hat S^\dagger\hat\alpha_I\hat S
=
\sum_J
\left(
{\mathsf U^{\rm B}_{IJ}\hat\alpha_J+}
{\mathsf V^{\rm B}_{IJ}\hat\alpha_J^\dagger}
\right).
\end{equation}

The mean graviton number is then
\begin{equation}
\langle\hat N\rangle
=
\sum_I|\mathcal G_I^D|^2
+
{\sum_{I,J}|\mathsf V^{\rm B}_{IJ}|^2.}
\label{eq:total_number}
\end{equation}
{ Because the terms are summed over the $I=(k, \lambda$) indices, the single-graviton resonant contributions in the channel \eqref{eq:displacement_sector} dominate this sum, leading to the 
to the benchmark estimate
for the average number of coherent graviton modes
\begin{equation}\label{Ncohfinal}
    \langle N\rangle_{\rm coh}^{\rm res}
    \sim10^{69}.
\end{equation}
}

{ For the resonant channel of the coherent displacement operator $\boldsymbol{\mathcal G}^D$, the number of squeezed gravitons with momenta in the coherent-displacement sector 
\eqref{eq:displacement_sector}, 
denoted by $\langle N_{\rm sq}^{\rm res~coh}\rangle$, which, as explained above, corresponds to a non-resonant channel, has been shown to be much smaller \eqref{eq:NsoftNumerical2phenobound} than the number $\langle N_{\rm sq}^{\rm max}\rangle$ of squeezed gravitons in the resonant squeezing channel \eqref{eq:squeezing_sector}, 
which was estimated in \cite{Dorlis:2025amf} 
to be of order ${\mathcal O}(10^6-10^7)$, in the dominant GR case (\emph{cf.} \eqref{eq:sqcorrgrav}). 
Thus,
\begin{equation}
    \langle N\rangle_{\rm total}^{\rm res~coh} = \langle N\rangle_{\rm coh}^{\rm res} + 
    \langle N_{\rm sq}^{\rm res~coh}\rangle 
    \simeq
    10^{69}
    +
    \langle N_{\rm sq}^{\rm res~coh}\rangle
    \simeq
    10^{69} 
    \,, \,\, \langle N_{\rm sq}^{\rm res~coh}\rangle  \ll \langle N_{\rm sq}^{\rm max}\rangle  \sim 10^6 - 10^7\,,\label{Ncoh69}
\end{equation}
for the benchmark parameters \eqref{Ncohfinal}. 

However, it should be remarked that the benchmark estimate \eqref{Ncohfinal}
should not be interpreted as a precision prediction.
The most reliable starting point for a complete numerical analysis is not to replace the Fourier transform
by the estimate in Eq.~\eqref{eq:I-estimate}, near the resonant shell $k \simeq 2\omega_{2p}$, but to retain its complete
momentum and polarization dependence. A full calculation should instead:
evaluate ${\mathcal I}^{ij}(\vec{k})$ analytically or numerically;
    contract it with the two TT polarization tensors;
    retain the resulting dependence on the direction
    $\hat{\vec{k}}$;
    evaluate the integral over the resonant momentum shell (\emph{cf.} \eqref{peak})     $k\simeq2\omega_{2p}$;
    and finally, sum over the two physical graviton polarizations.
This procedure would determine the numerical coefficient multiplying
Eq.~\eqref{eq:Ncoh-main} without assuming that the $10^{-8}$ estimate is
uniform over momentum space. This is left for a future work. 

Hence, the robust result is the scaling relation
\begin{equation}\label{robustaxionocc}
    \boxed{
    \Ncoh
    \propto
    \Ntwo^2
    \left(\frac{\mu_b}{M_{\rm Pl}}\right)^2
    (\mu_bT),
    }
\end{equation}
while the numerical value \eqref{Ncohfinal} should be regarded as a benchmark
estimate conditional on the assumed Fourier overlap.

On the other hand, in the resonant squeezing channel \eqref{eq:squeezing_sector}, the average number of squeezed gravitons, the (average) number of squeezed gravitons $N_{\rm sq}^{\rm max} \sim 10^6 - 10^7$ (\emph{cf.} \eqref{eq:sqcorrgrav}), is much larger than the number of coherent gravitons. Consequently, the corresponding state is very close to the squeezed vacuum and is, therefore, characterised by super-Poissonian statistics (\emph{cf.} Appendix~\ref{sec:appA}).

{ Finally, we remark that the above construction treats the axion
cloud as a prescribed classical coherent source.
A fully quantum treatment of the axion-graviton
system would require retaining the axion operators
and considering the entanglement between the
axionic and gravitational degrees of freedom.}}}}}

\subsection{Coherent-graviton occupation of a
LIGO-like GW vs. axion-induced graviton production}\label{sec:ligovsaxion}

%\vspace{0.2cm} 

As we have discussed above, the graviton occupation number associated with 
the 
characteristic volume equal to the cube of the wavelength of the monochromatic GW of frequency $f$ in, say, a LIGO interferometer~\cite{LIGOScientific:2016aoc}, is given by \eqref{eq:N_GW_local}~\cite{Dyson:2013hbl,Carney:2023nzz}. 
Par contrast, the coherent graviton mode emitted by the axion-cloud over its entire lifetime, $T$, 
\eqref{eq:Ncoh-main}, 
which, for maximal cloud occupation of the $2p$ state, 
and an illustrative duration satisfying $
    \mu_b T\sim10^{16}$,
yields
\begin{equation}
    {\Ncloud}^{\rm max}
    \sim
    10^{69}
{    \left(\frac{\Delta a_\star}{0.1}\right)}
{    \left(\frac{M}{M_\odot}\right)^2.}
    \label{eq:N_cloud_max}
\end{equation}

The estimates in Eqs.~\eqref{eq:N_GW_local} and
\eqref{eq:N_cloud_max} refer to different physical quantities.
The first estimates the energy-equivalent graviton occupation
inside a wavelength-sized region of a propagating gravitational
wave. The second estimates the accumulated coherent occupation
generated by an axion cloud over the duration of the production
process.

Three effects are particularly relevant: 

(i) \emph{Macroscopic source enhancement}:
The axion-cloud result contains the factor $\Ntwo^2$:
\begin{equation}
    \Ncloud
    \propto \Ntwo^2.
\end{equation}
Within the adopted coherent-source approximation, the graviton
emission amplitude is proportional to the axion-cloud occupation
$\Ntwo$, so the squared amplitude scales as $\Ntwo^2$.

A macroscopic axion cloud can therefore enhance the coherent
production of gravitons substantially, despite the suppression
associated with gravitational interactions.
This enhancement should not be interpreted as a universal
multiplicative factor applicable to every graviton observed by
LIGO~\cite{LIGOScientific:2016aoc}. It characterises the production process and the modes
included in the source calculation.

(ii) \emph{Accumulation over the production time}

The factor $\mu_b T$ in Eq.~\eqref{eq:Ncoh-main} (or, more generally, Eq.~\eqref{robustaxionocc}) accounts
for the assumed duration of the production process. A long-lived
source can accumulate a large integrated graviton occupation.
The production cannot, however, be extrapolated indefinitely
without accounting for effects such as cloud depletion,
backreaction and changes in the source dynamics.

(iii) \emph{Different spatial volumes and observables}

The local estimate in Eq.~\eqref{eq:N_GW_local} refers to a
specified volume near the detector, whereas
Eq.~\eqref{eq:N_cloud_max} refers to the occupation generated
by the source across the relevant modes.

There are \emph{additional factors} to be taken into account for the comparison, associated with the propagation from the Source to the Detector. 
A simplified illustration can be obtained by considering the
approximately isotropic emission of $N_{\rm emitted}$ gravitons
over a source-frame duration $T_{\rm src}$.
At a distance $r$, the number flux is approximately
\begin{equation}
    \mathcal{F}_N(r)
    \simeq
    \frac{N_{\rm emitted}}{4\pi r^2 T_{\rm src}},
    \label{eq:number_flux}
\end{equation}
assuming a nearly constant emission rate.
In natural units, $c=1$, the corresponding local number density
is
\begin{equation}
    n_g(r)
    \simeq
    \mathcal{F}_N(r)
    =
    \frac{N_{\rm emitted}}{4\pi r^2 T_{\rm src}}.
    \label{eq:number_density_propagated}
\end{equation}
The occupation associated with a wavelength-sized volume is
therefore estimated as
\begin{equation}
    N_{\lambda^3}(r)
    \simeq
    \frac{N_{\rm emitted}\lambda^3}
         {4\pi r^2 T_{\rm src}}.
    \label{eq:local_from_emitted}
\end{equation}

This relation assumes isotropic emission, a narrow frequency
distribution and an approximately constant production rate.
It is intended only to illustrate the distinction between the
total emitted number and a local occupation.

Consequently, the two numbers \eqref{eq:N_GW_local} and
\eqref{eq:N_cloud_max}
should not be compared directly.
A large number of gravitons produced near the source can correspond
to a much smaller occupation within a local wavelength-sized
volume at a large distance from the source.
For a realistic binary black-hole merger or another astrophysical
source, a more accurate calculation must account for the angular
distribution, time-dependent luminosity, waveform, frequency
spectrum and propagation distance. 
The appropriate comparison is therefore between the graviton
occupation inferred from the observed strain and the source-generated
radiation propagated to the detector, with consistent choices of
volume, duration and mode normalisation.
Hence, for detection, the local estimate, $\eqref{eq:N_GW_local}$, is the relevant one for testing whether the QG noise in a GW exhibits sub-Poissonian statistics, as discussed in Section \ref{sec:protectedsPS}. 

% Replacement for Sections 7 and 8 of DICE_2026_Proc_Mavromatos (2).tex.
% The existing labels sec:takagialternative and sec:realisticint are retained.
% No claims of a converged astrophysical Takagi spectrum or detector sensitivity are made.

\section{From the astrophysical squeezing kernel to physical supermodes}
\label{sec:takagialternative}

The preceding sections describe two processes driven by a superradiant
axion cloud: the interaction linear in the graviton field produces a
coherent gravitational wave, while the interaction quadratic in the
graviton field produces correlated graviton pairs
\cite{Dorlis:2025zzz,Dorlis:2025amf,Dorlis:2026gth}.
Their quantum states are characterised by different quantities. The
coherent component has a displacement amplitude $\gamma_I$, whereas the
pair-production process is described by a complex-symmetric squeezing
kernel $\mathcal G_{IJ}=\mathcal G_{JI}$, with
$I=(\lambda,\mathbf k)$ denoting graviton helicity and momentum.
It is the \emph{physical} kernel, rather than the total squeezed-graviton
occupation  that must be
analysed to determine the squeezed modes of the radiation.

The DMSV general-relativistic (GR) kernel is given in
{Eqs.~\eqref{eq:physicalG}--\eqref{eq:Iij} and,}
schematically, contains the factors
\begin{equation}
 \mathcal G^{\GR}_{IJ}(T)\;\propto\;
 f_k f_{k'}N_{2p}\,T\,
 \sinc\!\left[\frac{T}{2}(k+k'-2\omega_{2p})\right]
 e_{im}^{(\lambda)}(\hat{\mathbf k})
 e_{mj}^{(\lambda')}(\hat{\mathbf k}')
 \mathcal I^{ij}(\mathbf k+\mathbf k'),
 \label{eq:sec7physicalkernel}
\end{equation}
where
\begin{equation}
 \mathcal I^{ij}(\mathbf q)=
 \int d^3x\,e^{-i\mathbf q\cdot\mathbf x}
 \partial_i\Psi_{2p}(\mathbf x)\,
 \partial_j\Psi_{2p}(\mathbf x).
\end{equation}
The complete normalisation and polarisation conventions are those of
Ref.~\cite{Dorlis:2025amf}. The finite-time resonance favours
$k+k'\simeq 2\omega_{2p}$, while the spatial Fourier transform
favours small $|\mathbf k+\mathbf k'|$. Thus, the dominant GR
pairs have comparable momentum magnitudes and propagate in approximately
opposite directions. Neither condition fixes the complete Takagi modes.

\subsection{The Takagi problem and its variational approximation}
\label{sec:variational}

For a compact complex-symmetric kernel, the Autonne--Takagi
decomposition \cite{Autonne,Takagi1933,Houde:2024mkj} is
\begin{equation}
 \mathcal G=UDU^T,\qquad
 D=\diag(r_0,r_1,\ldots),\qquad
 \mathcal G u_\alpha^*=r_\alpha u_\alpha,\qquad
 r_0\geq r_1\geq\cdots\geq0.
 \label{eq:takagi}
\end{equation}
The columns $u_\alpha$ of $U$ are orthonormal in the one-graviton
Hilbert space. With the continuum creation-operator convention
\begin{equation}
 [\hat a_\lambda(\mathbf k),\hat a_{\lambda'}^\dagger(\mathbf k')]
 =\delta_{\lambda\lambda'}\delta^{(3)}(\mathbf k-\mathbf k'),
 \label{eq:ccr}
\end{equation}
the inner product is
\begin{equation}
 \langle u,v\rangle
 =\sum_{\lambda=R,L}\int d^3k\,
 u_\lambda^*(\mathbf k)v_\lambda(\mathbf k),
 \qquad \langle u_\alpha,u_\beta\rangle=\delta_{\alpha\beta}.
 \label{eq:inner}
\end{equation}
The corresponding collective graviton operators,
$\hat b_\alpha=\sum_Iu_{\alpha,I}^*\hat a_I$, obey
$[\hat b_\alpha,\hat b_\beta^\dagger]=\delta_{\alpha\beta}$.
The unitary matrix $U$ merely changes the mode basis; the active
squeezing transformation acts in those collective oscillators.

The largest squeezing strength obeys the exact variational principle
\begin{equation}
 r_0=\max_{\langle u,u\rangle=1}
 \left|\langle u,\mathcal G u^*\rangle\right|.
 \label{eq:sec7variational}
\end{equation}
This formula is used to \emph{derive} a finite-dimensional
approximation; it does not presume knowledge of the Takagi vectors.
Choose instead known orthonormal trial functions
$\{\phi_a(I)\}_{a=1}^{N}$, and write
\begin{equation}
 u_{\alpha,I}^{(N)}
 =\sum_{a=1}^N\phi_a(I)c_{a\alpha},
 \qquad
 \mathcal G_{ab}^{(N)}
 =\sum_{I,J}\phi_a(I)^*\mathcal G_{IJ}\phi_b(J)^*.
 \label{galerkin}
\end{equation}
The sums over $I,J$ denote momentum integrals and helicity sums.
For fixed trial functions, the \emph{unknown complex coefficients}
$c_{a\alpha}$ are obtained by solving
\begin{equation}
 \mathcal G^{(N)}c_\alpha^*
 =r_\alpha^{(N)}c_\alpha.
 \label{eq:sec7takagifinite}
\end{equation}
The coefficients specify the best Takagi modes within the chosen
trial subspace. One may use, for example, radial Gaussian--Laguerre functions and
angular harmonics, with helicity phases \footnote{The helicity phase is the phase acquired by a circular graviton polarisation tensor under a rotation of the transverse polarisation basis about the propagation direction.} treated consistently, but
these trial functions are not assumed to be physical Takagi modes.
Alternatively, radial quadrature can be used to discretise the
integral equation directly. The solvable Gaussian-Mehler model \cite{Dorlis:2025amf}
provides an independent benchmark for both procedures.

The approximation is improved by enlarging the radial and angular
trial spaces and independently refining the momentum and angular
quadratures. Near-degenerate singular values should be tested as
subspaces rather than by comparing individual, non-unique vectors. Let $\mathcal H_N$ denote the finite-dimensional trial space
spanned by the $N$ orthonormal basis functions,
\begin{equation}
\mathcal H_N
=
\operatorname{span}\{\phi_1,\ldots,\phi_N\}.
\end{equation}
The orthogonal projection onto this space is
\begin{equation}
P_N
=
\sum_{a=1}^{N}
|\phi_a\rangle\langle\phi_a|.
\end{equation}
Thus $P_N$ retains the components of a graviton wavefunction
lying in the chosen trial space. The corresponding
finite-dimensional approximation to the physical squeezing
kernel, reconstructed in the full Hilbert space, is
$P_N\mathcal G P_N^T$. The transpose, rather than the
Hermitian adjoint, appears because the squeezing kernel is
complex symmetric.
For a Hilbert--Schmidt kernel, a suitable nested and complete
projection converges in Hilbert--Schmidt norm,
\begin{equation}
 \|\mathcal G-P_N\mathcal G P_N^T\|_{\HS}\longrightarrow0,
 \qquad N\longrightarrow\infty.
 \label{eq:sec7HSconv}
\end{equation}
For realistic axion-cloud lifetimes, the finite-time
resonance in the squeezing kernel has a relative width
of order $(\mu_b T)^{-1}\sim 10^{-16}$. Consequently,
the integrals defining the projected Takagi matrix
elements require special numerical treatment.
Increasing the number of trial basis functions may
produce an apparently converged Takagi spectrum even
when these integrals have not been evaluated accurately.
We must therefore establish two independent forms of
convergence: convergence with increasing trial-space
dimension and convergence of the numerical integration
used to construct the projected squeezing kernel. The Gaussian model verifies the variational method against an
exactly soluble example, while the restricted-direction model
tests its application to the DMSV gravitational source.
However, neither determines the squeezing spectrum of the
complete three-dimensional gravitational kernel. Although
our preliminary three-dimensional calculations improve as
the trial basis is enlarged, convergence of the angular
integrals and the extremely narrow finite-time resonance
has not yet been established. Consequently, the physical
Takagi singular values and supermodes of the DMSV source
remain to be determined.

\subsection{The separate coherent-mode matching question}
\label{sec:sec7matching}

{The coherent displacement comes from the interaction linear in the graviton field and must be calculated independently of the squeezing kernel. As in Section~\ref{sec:cohgravdmsv}, $\gamma_I\equiv\mathcal G_I^D$ is the coherent amplitude of the physical mode $I=(\lambda,\mathbf k)$. Its projection onto a Takagi mode is}
\begin{equation}
 \beta_\alpha=\langle u_\alpha,\gamma\rangle,
 \qquad N_{\coh}=\|\gamma\|^2
 =\sum_\alpha|\beta_\alpha|^2.
 \label{eq:sec7beta}
\end{equation}
A large total coherent occupation $N_{\coh}$ does not determine the
occupation of any particular squeezed mode. Sub-Poissonian statistics arise only when the coherent displacement
of a squeezed Takagi mode is sufficiently large and appropriately
aligned with its squeezed quadrature. The coherent displacement must
overcome the excess number fluctuations of the squeezed vacuum,
while its phase must ensure that the reduced, rather than the
enhanced, quadrature fluctuations contribute to the graviton-number
variance. These conditions depend on the magnitude and phase of the
projected coherent amplitude $\beta_\alpha$, which must be calculated
from the physical DMSV source; the exact Fano-factor condition was discussed in
Section~\ref{sec:protectedsPS}. It is a conditional result, not a
prediction that all DMSV channels have $F_\alpha<1$.

For the $2p$ cloud, the coherent radiation is concentrated near
$k\simeq2\omega_{2p}$, while the GR pair kernel favours
$k+k'\simeq2\omega_{2p}$. Overlap of the coherent peak with the
pair resonance therefore samples a soft partner, $k'\simeq0$,
where the source Fourier transform, phase-space measure and finite
interaction time must all be retained. { In the analysis of \cite{Dorlis:2025amf} 
the two gravitons responsible for the dominant GR-induced contribution to squeezing were nearly anti-collinear and had comparable momentum magnitudes. 
Consequently, the soft-partner configuration discussed above is not the dominant configuration considered in that analysis.
As we discussed in section~\ref{sec:finalresdisplsq}, however, 
the finite lifetime and spatial localisation of the axion cloud imply that, even in this case, the squeezed coherent state \eqref{eq:DSstate} is strongly suppressed \eqref{eq:NsoftNumerical2phenobound}, but non-zero.}
This is a quantitative
source-matching problem, not a consequence of Takagi factorisation.

A useful diagnostic, defined even before all the individual Takagi
modes have been found, is
\begin{equation}
 \boxed{\displaystyle
 \mathcal M_2=
 \frac{\|\mathcal G\gamma^*\|^2}{\|\gamma\|^2}
 =\sum_\alpha r_\alpha^2
 \frac{|\beta_\alpha|^2}{N_{\coh}}.}
 \label{M2diagn}
\end{equation}
The identity follows immediately from
$\mathcal G=UDU^T$ and $\beta=U^\dagger\gamma$.
Thus $\mathcal M_2$ is a coherent-occupation-weighted average of
\emph{squared} squeezing strengths, not the number of squeezed
gravitons. It satisfies
\begin{equation}
 0\leq\mathcal M_2\leq r_0^2,\qquad
 \frac{\|P_\star\gamma\|^2}{N_{\coh}}
 \leq\frac{\mathcal M_2}{r_\star^2},
 \label{eq:sec7M2bound}
\end{equation}
where $P_\star$ projects onto Takagi modes with
$r_\alpha\geq r_\star>0$. A small value of $\mathcal M_2$ indicates that only a limited
fraction of the coherent gravitational radiation can occupy
strongly squeezed Takagi modes. More precisely, the fraction
of coherent occupation in modes with $r_\alpha\geq r_*$ is
bounded above by $\mathcal M_2/r_*^2$. However,
$\mathcal M_2$ depends only on the squeezing strengths
and the magnitudes $|\beta_\alpha|^2$, not on the phases
of the coherent displacements relative to the squeezed
quadratures. It therefore cannot, by itself, establish
sub-Poissonian graviton-number statistics.

For the physical GR source, direct evaluation requires
\begin{equation}
 \mathcal M_2(T)=
 \frac{\displaystyle\sum_\lambda\int d^3k\,
 \left|\displaystyle\sum_{\lambda'}\int d^3k'\,
 \mathcal G^{\GR}_{\lambda\mathbf k,\lambda'\mathbf k'}(T)
 \gamma_{\lambda'}^*(\mathbf k';T)\right|^2}
 {\displaystyle\sum_\lambda\int d^3k\,
 |\gamma_\lambda(\mathbf k;T)|^2}.
 \label{eq:sec7M2continuum}
\end{equation}
The finite-$T$ resonance and positive-frequency endpoint cannot
simply be replaced by unregulated delta functions before forming
the norm. A fully normalised, converged astrophysical evaluation of
$\mathcal M_2$ has not yet been established.

The coherent-matching question is distinct from the question of
\emph{detecting} gravitational squeezing. A terrestrial
interferometer measures optical quadratures, not the occupation of a
selected Takagi mode. We therefore turn from $\gamma$ and $\mathcal M_2$
to the covariance of the gravitational field that actually reaches
the detector.

\section{From source squeezing to interferometer observables}
\label{sec:realisticint}

The Autonne--Takagi decomposition discussed in
Section~\ref{sec:takagialternative} identifies the independent
squeezed-graviton supermodes generated by the DMSV axion cloud.
However, these supermodes are not necessarily the gravitational
modes accessible to a terrestrial interferometer. The detector
responds to gravitational radiation arriving along the line
of sight from the source, with a frequency- and
polarisation-dependent response. Moreover, the measured
quantity is an optical quadrature rather than graviton number.

The detection problem therefore consists of two distinct steps.
First, we must determine the quantum correlations of the
gravitational modes that reach the detector. Second, we must
calculate how these correlations are transferred to the
optical readout. Neither step requires the gravitational state
to exhibit sub-Poissonian graviton-number statistics.

\subsection{Quantum covariance of the gravitational source}

We evaluate the gravitational correlations in the displaced
squeezed state
\begin{equation}
|\Psi\rangle=D(\gamma)S(\mathcal G)|0\rangle,
\end{equation}
where $D(\gamma)$ describes the coherent gravitational
radiation and $S(\mathcal G)$ describes graviton-pair
squeezing. Defining the centred operators
$\delta\hat a_I=\hat a_I-\langle\Psi|\hat a_I|\Psi\rangle$,
we introduce the normal and anomalous covariance matrices
\begin{equation}
N_{IJ}
=
\langle\Psi|
\delta\hat a_J^\dagger\delta\hat a_I
|\Psi\rangle,
\qquad
M_{IJ}
=
\langle\Psi|
\delta\hat a_I\delta\hat a_J
|\Psi\rangle.
\label{eq:sec8NM}
\end{equation}
Because the coherent displacement cancels upon subtracting
the mean, these centred covariances are identical to
expectation values in the squeezed vacuum
$S(\mathcal G)|0\rangle$.
The matrix $N$ describes ordinary mode occupations and
correlations, whereas $M$ describes the anomalous correlations
associated with graviton-pair production.

With the convention that the squeezing generator contains
$\mathcal G_{IJ}\hat a_I^\dagger\hat a_J^\dagger/2-
\mathrm{H.c.}$, these matrices are
\begin{equation}
\boxed{
\begin{aligned}
N&=
U\operatorname{diag}(\sinh^2r_\alpha)U^\dagger,\\
M&=
U\operatorname{diag}
(\sinh r_\alpha\cosh r_\alpha)U^T.
\end{aligned}}
\label{eq:sec8covTakagi}
\end{equation}
The coherent displacement affects the mean gravitational
field but not these centred covariances. Consequently, the
quantum fluctuations relevant to interferometric detection
can be investigated independently of the question of
sub-Poissonian graviton-number statistics.

In the weak-squeezing regime, $r_\alpha\ll1$, the
hyperbolic functions may be expanded as
$\sinh r_\alpha\simeq r_\alpha$ and
$\cosh r_\alpha\simeq1$. Using the Takagi decomposition
$\mathcal G=U\operatorname{diag}(r_\alpha)U^T$,
we therefore obtain
\begin{equation}
N\simeq\mathcal G\mathcal G^\dagger,
\qquad
M\simeq\mathcal G.
\end{equation}
The physical distinction is that $M$ measures the
anomalous correlations arising from the amplitude
for graviton-pair production and is first order in
the squeezing kernel. By contrast, $N$ measures
graviton occupation, which is proportional to the
pair-production probability and is therefore
second order in the squeezing kernel.
Consequently, anomalous correlations are the leading
signature of weak gravitational squeezing, although
their experimental accessibility requires a separate
detector-response calculation.
For stronger squeezing, the full hyperbolic functions in
Eq.~\eqref{eq:sec8covTakagi} must be retained.

\subsection{Which gravitational modes can the detector access?}

A normalised gravitational wavepacket $f$ defines the
annihilation operator
\begin{equation}
\hat b_f=\sum_I f_I^*\hat a_I,
\qquad
\sum_I|f_I|^2=1.
\end{equation}
The corresponding centred normal and anomalous moments are
\begin{equation}
{n_f=f^\dagger Nf=\langle\delta\hat b_f^\dagger\delta\hat b_f\rangle,}
\qquad
{m_f=f^\dagger Mf^*=\langle(\delta\hat b_f)^2\rangle.}
\label{eq:sec8filteredNM}
\end{equation}

For the gravitational quadrature
\begin{equation}
\hat X_{f,\varphi}
=
\frac{1}{\sqrt2}
\left(
\hat b_f e^{-i\varphi}
+\hat b_f^\dagger e^{i\varphi}
\right),
\end{equation}
we obtain
\begin{equation}
\operatorname{Var}(X_{f,\varphi})
=
\frac12+n_f+
\operatorname{Re}(m_fe^{-2i\varphi}).
\end{equation}
Minimisation over the quadrature phase gives
\begin{equation}
\boxed{
\operatorname{Var}(X_f)_{\min}
=
\frac12+n_f-|m_f|.
}
\label{eq:sec8minvar}
\end{equation}
Thus this particular gravitational wavepacket exhibits
subvacuum quadrature squeezing if
\begin{equation}
\boxed{|m_f|>n_f.}
\label{eq:sec8criterion}
\end{equation}

This provides a sufficient nonclassicality witness for an
accessible gravitational mode. It is not enough that the
complete gravitational state possess large squeezing
parameters: the detector must have access to a combination
of modes in which the anomalous correlation exceeds the
normal occupation contribution.

\subsection{The directional-access problem}

This distinction is particularly important for the DMSV
astrophysical source. The dominant GR pair-production
process favours approximately opposite graviton momenta,
\begin{equation}
\mathbf k'\simeq-\mathbf k,
\qquad
k\simeq k'\simeq\mu_b.
\end{equation}
A distant terrestrial interferometer receives gravitational
radiation travelling towards Earth, whereas the correlated
partner of a nearly back-to-back pair generally propagates
in the opposite direction.

The consequence can be understood using an ideal
two-mode squeezed state,
\begin{equation}
\widehat S_2(r)
=
\exp\left[
r\left(
\hat a_+^\dagger\hat a_-^\dagger
-\hat a_+\hat a_-
\right)
\right].
\end{equation}
Its nonvanishing second moments include
\begin{equation}
\begin{aligned}
\langle\hat a_+^\dagger\hat a_+\rangle
&=\sinh^2r,\\
\langle\hat a_+\hat a_-\rangle
&=\sinh r\cosh r,
\end{aligned}
\label{eq:sec8twomode}
\end{equation}
whereas
\begin{equation}
\langle\hat a_+\hat a_+\rangle=0.
\end{equation}

If only the $+$ mode is accessible, tracing over the
unobserved $-$ mode leaves a thermal reduced state.
For this accessible mode,
\begin{equation}
n_+=\sinh^2r,
\qquad
m_+=0,
\end{equation}
and therefore
\begin{equation}
\boxed{
\operatorname{Var}(X_+)
=
\frac12\cosh(2r).
}
\label{eq:sec8thermal}
\end{equation}

Although the complete two-mode state is squeezed and
entangled, its individual reduced mode does not exhibit
subvacuum quadrature fluctuations. Instead, it has excess
noise, which by itself cannot distinguish a quantum
gravitational state from classical stochastic gravitational
radiation
\cite{Carney:2023nzz,Carney:2024dsj,Bao:2026prd,Fang:2026qrn}.

This example identifies a potentially important limitation
for terrestrial detection of the dominant DMSV squeezing
channel. It does not, however, establish that the
experimentally accessible anomalous covariance vanishes.
The physical DMSV kernel has finite angular and spectral
widths and is not an exact back-to-back delta function.
Consequently, same-direction anomalous correlations may
remain, although their amplitudes can be strongly suppressed.

For two accessible gravitational wavepackets $f_A$ and
$f_B$, the relevant correlations are
\begin{equation}
\boxed{
\begin{aligned}
\mathscr N_{AB}
&=f_A^\dagger Nf_B,\\
\mathscr M_{AB}
&=f_A^\dagger Mf_B^*.
\end{aligned}}
\label{eq:sec8network}
\end{equation}
These quantities must be evaluated using the full DMSV
kernel and wavepackets incorporating the propagation
geometry, detector antenna response and observational
bandwidth.

In particular, two terrestrial interferometers observing
the same distant source do not automatically gain access
to the oppositely propagating member of a graviton pair.
The accessible gravitational correlations must therefore
be calculated before making claims about observable
nonclassicality.

\subsection{Transfer of gravitational correlations to the optical readout}

The second part of the detection problem concerns the
response of the interferometer. The output optical field
is influenced by the incident gravitational radiation,
optical vacuum fluctuations, the mechanical motion of
the interferometer, and optical losses.

{Let $\Omega$ denote the Fourier analysis frequency (not the laser carrier frequency). The vectors $\mathbf x_{\rm opt}$, $\mathbf x_g$ and $\mathbf x_{\rm loss}$ collect the incident optical, detector-accessible gravitational and loss-channel quadrature fluctuations, respectively; $\mathbf y$ denotes the measured optical output quadratures. In a linearised input--output description, these outputs can be written schematically as}
\begin{equation}
\mathbf y(\Omega)
=
H_{\mathrm{opt}}(\Omega)
\mathbf x_{\mathrm{opt}}(\Omega)
+
H_g(\Omega)\mathbf x_g(\Omega)
+
H_{\mathrm{loss}}(\Omega)
\mathbf x_{\mathrm{loss}}(\Omega).
\label{eq:sec8optIO}
\end{equation}
Here $H_g$ incorporates the gravitational coupling
to the interferometer, its mechanical and optical
response, and the projection onto the gravitational
modes accessible along the line of sight. The matrices $H_{\mathrm{opt}}$ and
$H_{\mathrm{loss}}$ describe the optical and loss
channels.
The measured output of a gravitational-wave interferometer
is an optical quadrature, rather than a graviton-number
observable. 
The matrices $H_{\mathrm{opt}}$, $H_g$ and
$H_{\mathrm{loss}}$ describe the frequency-dependent
transfer of these fluctuations to the optical readout.

The covariance of these accessible gravitational modes
is determined by the normal and anomalous matrices
$N$ and $M$ obtained from the DMSV squeezing kernel.
Propagation through the detector transfers this
gravitational covariance to the outgoing optical field.
Whether the resulting contribution is measurable,
and whether it constitutes an unambiguous witness of
gravitational nonclassicality, are separate questions
requiring a calibrated detector-response calculation.
{Let $V_g$ denote the symmetrised covariance matrix of the gravitational input quadratures, $(V_g)_{ab}=\frac12\langle\{\delta x_{g,a},\delta x_{g,b}\}\rangle$, with expectation values taken in the incident gravitational state. }
In a frequency-domain formulation the corresponding
frequency arguments and complex conjugations must be
treated consistently.

{The normal and anomalous gravitational covariances, $N_g\equiv N$ and $M_g\equiv M$ expressed in the accessible gravitational mode basis, determine the covariance matrix $V_g$}
of the gravitational field quadratures. For a linearised
interferometer, the gravitational contribution to the
optical output covariance is
\begin{equation}
V_y^{(g)}=H_g V_g H_g^T,
\end{equation}
where $H_g$ describes the transfer of the accessible
gravitational quadratures to the measured optical
quadratures. Here the expression is written for real
time-domain quadrature variables; in the frequency
domain the corresponding spectral-density relation
involves the Hermitian conjugate of the transfer matrix.

{For comparison, consider an \emph{auxiliary complex-linear mode map} $\hat{\mathbf b}_{\rm lin}=H_g^{(\mathrm c)}\hat{\mathbf a}_g$, in which the selected output annihilation amplitudes depend only on gravitational input annihilation amplitudes. Define its anomalous covariance $M_{y,\rm lin}^{(g)}=\langle\delta\hat{\mathbf b}_{\rm lin}\,\delta\hat{\mathbf b}_{\rm lin}^T\rangle$. Using the Takagi representation, this becomes}
\begin{equation}
{M_{y,\rm lin}^{(g)}}
{=H_g^{(\mathrm c)}U\operatorname{diag}}
(\sinh r_\alpha\cosh r_\alpha)
{U^T(H_g^{(\mathrm c)})^T,}
\label{eq:sec8detTakagi}
\end{equation}
{where $H_g^{(\mathrm c)}$ is \emph{not} the real quadrature transfer matrix $H_g$ of Eq.~\eqref{eq:sec8optIO}. The columns of $U$ identify the squeezed modes at the source, while $H_g^{(\mathrm c)}U$ describes their projection onto these selected complex amplitudes. In a realistic optomechanical readout, one instead uses the full quadrature covariance relation above.}
{A strongly squeezed source}
mode can therefore make a negligible contribution to
the detector output if its overlap with the detector
response is small.

The full measured covariance also receives contributions
from the incoming optical field, radiation-pressure
backaction and optical losses. The use of the full
quadrature covariance is important because a realistic
optomechanical interaction generally mixes annihilation
and creation operators. Consequently, the Takagi modes
of the gravitational source do not, in general, coincide
with the optical modes measured at the detector.

\subsection{What would constitute evidence of squeezed gravitons?}

The existence of a nonzero anomalous covariance in the
gravitational source does not by itself establish an
experimentally observable quantum signature. Neither
does an increase in the optical output noise.

The experimental task is to identify an accessible
gravitational mode or set of correlated modes whose
covariance exhibits a nonclassical property, and then
determine whether that property survives propagation
through the calibrated interferometer response.

For a single accessible gravitational wavepacket,
Eq.~\eqref{eq:sec8criterion} provides one possible
source-level test. More general multimode correlations
may require joint measurements and corresponding
entanglement or nonclassicality criteria. 
A convincing experimental demonstration must also
exclude explanations based on classical stochastic
gravitational radiation and quantum correlations generated
within the optical detector itself. Thus, even if the
gravitational input is nonclassical, a measurable optical
covariance is not automatically an unambiguous witness
of gravitational quantisation.

This programme is distinct from the earlier proposal to
identify sub-Poissonian graviton-number statistics.
An ideal sub-Poissonian gravitational state does not
necessarily generate a sub-Poissonian optical photocurrent,
and a terrestrial interferometer is not a direct
graviton-counting instrument. The covariance approach
instead begins with the observables to which the detector
naturally responds.

The central unresolved calculation is therefore the
projection of the full DMSV normal and anomalous
covariances onto realistic detector response functions.
It must establish whether the small same-direction
correlations surviving the predominantly back-to-back
GR pair-production process are large enough to produce
a measurable and demonstrably nonclassical optical
signature.

To recapitulate, the analysis in \cite{Dorlis:2025amf} indicates significant GR-induced (vacuum) squeezing
for sufficiently long-lived axion clouds and discusses
phenomenological upper bounds on cloud lifetimes from the
non observation of squeezed graviton states.
The calculations discussed here do not invalidate that result;
rather, they address a more detailed question concerning the
actual supermodes, coherent matching, and observables. However, these quantities have not yet been established for realistic physical parameter values.

Before closing we discuss some important points about the 
possibility of detecting the previously mentioned enhanced quantum effects of squeezed gravitons in GW. Specifically, we address the question of whether the enhanced quantum effects arising from the collective behaviour of the macroscopic axion cloud in the DMSV astrophysical model~\cite{Dorlis:2025amf} can survive the limitations discussed in \cite{Bao:2026prd} and \cite{Fang:2026qrn}. These works argue that quantum effects in weakly coupled waves may be suppressed in realistic, far-field detectors because such detectors cannot resolve the fundamental modes of a field. Instead, they couple to coarse-grained effective modes~\cite{Bao:2026prd}, a process that can wash out nonclassical effects. Furthermore, these effects are suppressed by additional powers of the weak coupling. Quadrature and number statistics, entanglement, and decoherence all play important roles in this suppression. In \cite{Fang:2026qrn}, it is argued that the loss of coherence would cause macroscopically squeezed states to appear as classical thermal states to a single detector. 

In this latter respect, we note that the possibility of our squeezed-graviton effects appearing as thermal noise has already been discussed in \cite{Dorlis:2025amf,Mavromatos:2025ofn}. 
Indeed, in the DMSV model, the multi-mode squeezed graviton state possesses \emph{intrinsic directional entanglement}, making the process of tracing out unobserved modes non-trivial. This process can yield thermal states, resulting in enhanced thermal noise in an interferometer, or more complex mixed quantum states.

{Nevertheless, we believe that the \emph{polarisation-entangled nature} of the astrophysically produced squeezed states proposed in \cite{Dorlis:2025zzz,Dorlis:2025amf,Dorlis:2026gth}, together with the possibility of sub-Poissonian statistics in appropriately displaced modes and significant advances in quantum technologies for detectors expected in the near future~\cite{Tobar:2023ksi,Shenderov:2024rup,Manikandan:2025hlz,Manikandan:2025dea}, offers a promising way forward.}
Developing this approach, together with adapting the mathematical formalism presented in Section \ref{sec:takagialternative} to the specific conditions encountered in realistic physical detection, lies beyond the scope of the present article and is left for future work.

\section*{Acknowledgements}
%\vspace{0.2cm}

NEM would like to thank H.T. Elze and the other organisers of the \emph{12th  International Workshop, DICE 2026} (Castello Pasquini/Castiglioncello, Tuscany, Italy,  October 5-9 2026),  for the invitation to give a plenary talk, and for organising such an interesting and thought-stimulating meeting.
The work of NEM and SS is supported in part by the UK Science and Technology
Facilities research Council (STFC) under
the research grant ST/C004231/1 (UKRI4231). NEM also acknowledges participation in the COST Association Actions CA21136 ``Addressing observational tensions in cosmology with systematics and fundamental physics (CosmoVerse)” and CA23130 ``Bridging high and low energies in search of quantum gravity (BridgeQG)".

\appendix

\section{Coherent, squeezed vaccuum and (displaced) squeezed coherent states}\label{sec:appA}

%\vspace{0.2cm}

In this Appendix we elucidate the basic criterion for the existence of sub-Poissonian statistics by examining the oversimplified case of single mode quantum states. We begin with a classification of quantum states, and then we argue that the displaced squeezed coherent states, which we define below, exhibit sub-Poissonian statistics, in the sense that their Fano factor being less than unity $F<1$ (\emph{cf.} section \ref{sec:qgfeaturesGW}).

\subsection{Coherent states}\label{sec:coh}

A coherent state is
described by the state vector:
\begin{equation}\label{supercoh}
|\alpha\rangle
=
e^{-|\alpha|^2/2}
\sum_{n=0}^{\infty}
\frac{\alpha^n}{\sqrt{n!}}
|n\rangle.
\end{equation}
Thus it is not an eigenstate of the number operator, that is, it is \emph{not} a state with a fixed number of quanta, but a superposition of Fock space states. 
The quanta number distribution is
\begin{equation}
P(n)
=
e^{-|\alpha|^2}
\frac{|\alpha|^{2n}}{n!}.\label{probcoh}
\end{equation}
The mean quanta number is
\begin{equation}
\langle N\rangle
=
|\alpha|^2,
\end{equation}
and the variance is
\begin{equation}
(\Delta N)^2
=
|\alpha|^2.
\end{equation}

Hence
the Fano factor
\begin{equation}
F
=
\frac{(\Delta N)^2}{\langle N\rangle}
=
1.
\end{equation}

Therefore coherent  states exhibit exactly Poissonian statistics. In general they are indistinguishable from classical states. 

\subsection{Squeezed Vacuum single-mode states}\label{sec:squeezed}

A single-mode squeezed vacuum state is defined as
\begin{equation}\label{Sqopedef}
|\xi\rangle=S(\xi)|0\rangle,
\quad S(\xi)
=
\exp\left[
\frac{1}{2}
\left(
\xi^* a^2-\xi a^{\dagger 2}
\right)
\right],
\end{equation}
with $\xi$ the squeezing parameter, 
\begin{equation}
\xi=r e^{i\theta}, \qquad r\, \in \mathbb R, \quad \theta \in [0, 2\pi)\,.
\end{equation}
The mean number of squeezed quanta (gravitons in our case of interest here) is given by:
\begin{equation}\label{meannumberquanta}
\bar n_s
=
\langle N\rangle
=
\sinh^2 r.
\end{equation}
The number variance is
\begin{equation}
(\Delta N)^2
=
2\bar n_s(\bar n_s+1).
\end{equation}
Therefore,
\begin{equation}
F
=
\frac{(\Delta N)^2}{\bar n_s}
=
2(\bar n_s+1) \, > \, 1  \quad (r > 0)\,,
\end{equation}
implying that 
the squeezed vacuum exhibits strongly super-Poissonian statistics. The physical origin of this enhancement is the pairwise creation of quanta, leading to correlations among occupation numbers.

\subsection{ Squeezed coherent states (also known as Displaced squeezed states)}\label{sec:sqcoh}

A Displaced Squeezed  state, or, as is more commonly known, Squeezed Coherent State (given that the coherent state is obtained by the action of the displacement operator on the vacuum), is given by
\begin{equation}\label{displsqst}
|\alpha,\xi\rangle
=
D(\alpha)S(\xi)|0\rangle, \quad D(\alpha)
=
\exp(\alpha a^\dagger-\alpha^* a), \quad \qquad 
\xi = r e^{i\theta}\,,
\end{equation}
with $D(\alpha)$ the displacement operator, $\alpha$ the coherent amplitude, and $\xi$ the squeezing parameter.

It is important to stress that the order of the two operators matters, given that the displacment and squeezing operators do not commute.
For a single mode, we are dealing with here, 
\begin{equation}
\hat S^\dagger(\xi)\hat a\hat S(\xi)
=
\hat a\cosh r
-
{e^{i\theta}\hat a^\dagger\sinh r}
\end{equation}
{with the squeezing-operator convention of Eq.~\eqref{Sqopedef}. }
Consequently,
\begin{equation}
\hat S(\xi)\hat D(\beta)
=
\hat D(\alpha)\hat S(\xi),
\end{equation}
where
\begin{equation}
\alpha
=
\beta\cosh r
-
e^{i\theta}\beta^*\sinh r.
\label{alphaBeta}
\end{equation}
The precise signs in the identity \eqref{alphaBeta} depend on
the convention adopted for the squeezing
operator \eqref{Sqopedef}. If instead the squeeze operator is defined with the opposite sign in its exponent, as in the DMSV approach \eqref{Scattering_Multimode_Squeeze_GR}, 
the sign in front of the $\beta^*$ term in \eqref{alphaBeta} becomes positive

The number statistics depend on
the paramaters of the state:
(i) Coherent~amplitude: $\alpha = |\alpha|\, e^{i\phi}$, 
(ii) squeezing~strength: $ r $,
and (iii) 
squeezing~phase: $\theta$.
Depending on these parameters, the Fano factor may satisfy
$F<1$, leading to sub-Poissonian statistics, or
$F>1$, leading to super-Poissonian statistics.
Thus squeezing alone does not determine the nature of the number statistics. The Fano factor depends not only on the coherent amplitude \(\alpha\), but also on the squeezing strength \(r\) and the relative phase between \(\alpha\) and the squeezing axis.

Upon defining the number operator
$
N=a^\dagger a$,
the mean occupation number is given by
\begin{align}
\bar n=\langle N\rangle.
\end{align}
The mean number of squeezed quanta after the displacement is
\begin{equation}
\langle N \rangle
=
\langle0|
S^{\dagger}(\xi)
D^{\dagger}(\alpha)
\hat{a}^{\dagger}\hat{a}
D(\alpha)
S(\xi)
|0\rangle.
\end{equation}
Using the transformation property of the displacement operator,
$D^{\dagger}(\alpha)\hat{a}D(\alpha)
=
\hat{a}+\alpha$,
it follows that
$
D^{\dagger}(\alpha)
\hat{a}^{\dagger}\hat{a}
D(\alpha)
=
\hat{a}^{\dagger}\hat{a}
+\alpha\hat{a}^{\dagger}
+\alpha^{*}\hat{a}
+|\alpha|^{2}$. 
Therefore,
\begin{equation}
\langle\hat{n}\rangle
=
\langle\hat{a}^{\dagger}\hat{a}\rangle_{s}
+\alpha\langle\hat{a}^{\dagger}\rangle_{s}
+\alpha^{*}\langle\hat{a}\rangle_{s}
+|\alpha|^{2},
\end{equation}
where the expectation values are evaluated with respect to the squeezed vacuum state
$|\psi_{s}\rangle=S(r)|0\rangle$.
Since the squeezed vacuum has vanishing first moments,
$
\langle\hat{a}\rangle_{s}
=
\langle\hat{a}^{\dagger}\rangle_{s}
=
0$, the cross terms disappear, leaving
\begin{equation}
\langle N \rangle
=
\langle\hat{a}^{\dagger}\hat{a}\rangle_{s}
+
|\alpha|^{2}.
\end{equation}
Using the well-known result for the squeezed vacuum, $
\langle\hat{a}^{\dagger}\hat{a}\rangle_{s}
=
\sinh^{2}r$,
which follows from the Bogoliubov transformation~\cite{Scully_Zubairy_1997}
$
S^\dagger a S=\mu a-\nu a^\dagger,\,
\mu=\cosh r,
\, 
\nu=e^{i\theta}\sinh r$,
one finally obtains
for the mean number of squeezed quanta (gravitons in the astrophysical DMSV case~\cite{Dorlis:2025amf}):
\begin{equation}\label{meannsqcoh}
\boxed{ \bar n = 
\langle N \rangle
=
|\alpha|^{2}
+
\sinh^{2}r.
}
\end{equation}
This formula can be readily understood from the 
physical interpretation of the displacement parameter $\alpha$ as labelling a coherent state, whose mean number is given by $|\alpha|^2$. 
Consequently, the probability of finding exactly $n$ quanta is
given by 
the coherent state distribution \eqref{probcoh}, 
which, as discussed above, is a Poisson distribution with mean $
\langle n\rangle=|\alpha|^{2}$. 
For the displaced squeezed state, therefore, 
\eqref{displsqst}, the displacement operator introduces the coherent contribution $|\alpha|^{2}$ to the mean number of quanta, whereas the squeezing operator contributes an additional $\sinh^{2}r$ quanta arising from quantum fluctuations. Since the squeezed vacuum satisfies
$
\langle\hat{a}\rangle=0$,
there are no interference terms between the coherent and squeezed contributions. Therefore, the mean number of quanta is simply given by \eqref{meannsqcoh}.

The number variance is then given by:
\begin{align}
(\Delta N)^2
=
|\alpha|^2
\Big[
\cosh(2r)
-\cos(2\phi-\theta)\sinh(2r)
\Big]
+2\sinh^2 r(\sinh^2 r+1)\,,
\end{align}
and the Fano factor is
\begin{align}\label{Fanbosqcohstate}
\boxed{
F
=
\frac{
|\alpha|^2
\Big[
\cosh(2r)
-\cos(2\phi-\theta)\sinh(2r)
\Big]
+2\sinh^2 r(\sinh^2 r+1)
}{
|\alpha|^2+\sinh^2 r
}
}.
\end{align}

Let us discuss various examples, to demonstrate the emergence of both super- and sub- Poissonian statistics, depending on the values of the parameters of the state, $r, \phi, \alpha$.
\vskip.5cm

\paragraph*{Large coherent amplitude limit:}

In the regime
\begin{align}
|\alpha|^2\gg \sinh^2 r,
\end{align}
the Fano factor simplifies to
\begin{align}
F
\simeq
\cosh(2r)
-\cos(2\phi-\theta)\sinh(2r).
\end{align}

This can be written as
\begin{align}\label{phasealignment}
F
\simeq
e^{-2r}
\quad \text{when} \quad
2\phi-\theta=0 \quad ({\rm modulo}\, 2\pi),
\end{align}
\emph{i.e.} when the coherent displacement is aligned with the squeezed quadrature. In this case,
\begin{align}
F<1, \qquad r > 0\,,
\end{align}
and the state is sub-Poissonian.

Conversely,
\begin{align}
F
\simeq
e^{2r}
\quad \text{when} \quad
2\phi-\theta=\pi,
\end{align}
which gives a strongly super-Poissonian state. 

In the absence of squeezing: \(r=0\), we recover the Poisson distribution of the coherent state: $F=1$.

\vskip.5cm
\paragraph*{Implication for GW:}

For a GW mode described by a squeezed coherent graviton state with large occupation number \(N\simeq |\alpha|^2\), the Fano factor approximates
\begin{align}
F \simeq
\cosh(2r)-\cos(2\phi-\theta)\sinh(2r).
\end{align}
Thus, even for macroscopic GW, it is possible to obtain sub-Poissonian statistics, 
provided the coherent amplitude is aligned with the squeezed quadrature, $2\phi = \theta$:
\begin{align}
F = e^{-2r} <1\,, \qquad r > 0\,.
\end{align}

This regime corresponds to nonclassical graviton-number statistics in a strongly classical-looking gravitational-wave background.

Let us finish this Appendix by discussing more general conditions for the Fano factor of displaced squeezed coherent states to be less than unity, which would imply sub-Poisonian statistics. From \eqref{Fanbosqcohstate}, the condition $F < 1$ trranslates to 
\begin{equation}
|\alpha|^2
\left[
\cosh(2r)-\cos(2\phi-\theta)\sinh(2r)
\right]
+2\sinh^2r(\sinh^2r+1)
<
|\alpha|^2+\sinh^2r.
\end{equation}
Rearranging yields the condition
\begin{equation}
|\alpha|^2
\left[
\cosh(2r)
-\cos(2\phi-\theta)\sinh(2r)
-1
\right]
<
{-\sinh^2r\left(2\sinh^2r+1\right).}
\end{equation}
The minimum value of the Fano factor is obtained for
\(
2\phi-\theta=0
\)
(mod \(2\pi\)), for which
\begin{equation}
\cosh(2r)-\sinh(2r)=e^{-2r},
\end{equation}
and the condition simplifies to
\begin{equation}\label{cond1}
|\alpha|^2
{\left(1-e^{-2r}\right)}
{>}
\sinh^2r\left(2\sinh^2r+1\right).
\end{equation}
In terms of the mean (average) number of squeezed quanta $\bar n_s$ 
\eqref{meannumberquanta}, we may write \eqref{cond1}
as:
\begin{equation}\label{cond1b}
|\alpha|^2 > \frac{\bar n_s \, \left(2\, \bar n_s +1\right)}{\left(1 - e^{-2r}\right)}.
\end{equation}

Using the identity
\begin{equation}
e^{-2r}
=
\left(\sqrt{\bar{n}_s+1}-\sqrt{\bar{n}_s}\right)^2,
\end{equation}
the threshold can be expressed solely in terms of the squeezed-quanta number,
\begin{equation}
|\alpha|^2>
\frac{\bar{n}_s\left(2\bar{n}_s+1\right)}
{1-
\left(\sqrt{\bar{n}_s+1}-\sqrt{\bar{n}_s}\right)^2
}.
\end{equation}
Equivalently, using
\begin{equation}
1-
\left(\sqrt{\bar{n}_s+1}-\sqrt{\bar{n}_s}\right)^2
=
2\sqrt{\bar{n}_s}
\left(\sqrt{\bar{n}_s+1}-\sqrt{\bar{n}_s}\right),
\end{equation}
one obtains the compact expression
\begin{equation}\label{finalcond}
|\alpha|^2>
\frac{\sqrt{\bar{n}_s}\left(2\bar{n}_s+1\right)}
{2\left(\sqrt{\bar{n}_s+1}-\sqrt{\bar{n}_s}\right)}.
\end{equation}
For large $\bar n_s \gg 1$,  we can approximate the threshold \eqref{finalcond}, to leading order in an $1/\bar n_s \ll 1$ expansion, by:
\begin{align}\label{alphanbarlarge}
  |\alpha |^2 \gtrsim 2\, \bar n_s^2\,.  
\end{align}
Generalisations of \eqref{alphanbarlarge} which are encountered in the DMSV astrophysical system~\cite{Dorlis:2025zzz,Dorlis:2025amf} are discussed in section \ref{sec:qgfeaturesGW} of the main text.

\subsubsection{Coherent States and Classical Gravity Waves}

A coherent graviton state is defined by
\eqref{supercoh}, and, as discussed above, is an eigenstate of the annihilation operator.

The metric perturbation operator can be expanded as
\begin{equation}\label{hgrav}
\hat h_{\mu\nu}(x)
=
\sum_{\mathbf{k},\lambda}
\left[
h_{\mathbf{k},\lambda}(x)a_{\mathbf{k},\lambda}
+
h^*_{\mathbf{k},\lambda}(x)a^\dagger_{\mathbf{k},\lambda}
\right].
\end{equation}
For a coherent state,
\begin{equation}
\langle \alpha |
\hat h_{\mu\nu}(x)
|\alpha\rangle
=
h^{\rm cl}_{\mu\nu}(x),
\end{equation}
where $h^{\rm cl}_{\mu\nu}(x)$ satisfies the classical linearized Einstein equations.

Therefore, a detector measuring only the mean strain signal
$
h(t)$ observes exactly the same waveform predicted by classical gravity.

\subsubsection{Large Occupation Number Limit}

As already mentioned, astrophysical gravitational waves contain an enormous number of gravitons, $
N \gg 1.
$~\cite{Carney:2023nzz} (see also footnote \ref{GWnograv}).
Since for a coherent state,
$
\langle N\rangle
=
|\alpha|^2$,
and
$
(\Delta N)^2
=
\langle N\rangle$, 
we have, 
\begin{equation}
\frac{\Delta N}{N}
=
\frac{\sqrt{N}}{N}
=
\frac{1}{\sqrt N}.
\end{equation}
So, as $N$ becomes very large,
\begin{equation}
\frac{\Delta N}{N}
\rightarrow 0,
\end{equation}
and the coherent state approaches the classical-wave limit. 
This is why present gravitational-wave observatories effectively measure classical gravitational radiation.

\subsection{Second-Order Coherence and signatures beyond classicality}\label{sec:2ordcoh}

The second-order correlation (or coherence) function is
\begin{equation}\label{g0}
g^{(2)}(0)
=
\frac{
\langle a^\dagger a^\dagger a a\rangle
}{
\langle a^\dagger a\rangle^2
}.
\end{equation}
For a coherent state,
\begin{equation}
g^{(2)}(0)=1.
\end{equation}
This corresponds to purely Poissonian arrival statistics.
Since classical coherent waves also satisfy
\begin{equation}
g^{(2)}(0)=1,
\end{equation}
this measurement alone cannot distinguish a coherent graviton state from a classical gravitational wave.

To establish the quantum nature of gravitational radiation, one must measure observables that have no classical analogue:

\vskip.5cm 
\paragraph*{Antibunching:}
A nonclassical state can satisfy
\begin{equation}\label{antibunching}
g^{(2)}(0)<1.
\end{equation}
This phenomenon is known as antibunching. Such behavior cannot arise from a classical stochastic wave and would constitute strong evidence for graviton quantization.
\vskip.5cm 
\paragraph*{Sub-Poissonian Statistics:}
A stronger criterion is
\begin{equation}
F<1.
\end{equation}
Equivalently,
\begin{equation}
(\Delta N)^2
<
\langle N\rangle.
\end{equation}
This indicates suppressed graviton-number fluctuations and cannot be reproduced by ordinary classical random fields.
\vskip.5cm \paragraph*{Quadrature Squeezing:}
Introducing quadrature operators
\begin{equation}
X
=
\frac{1}{\sqrt2}(a+a^\dagger),
\quad 
P
=
\frac{1}{i\sqrt2}(a-a^\dagger),
\end{equation}
the uncertainty relation becomes
\begin{equation}
(\Delta X)^2(\Delta P)^2
\ge
\frac14.
\end{equation}
A squeezed state satisfies
\begin{equation}
(\Delta X)^2
<
\frac12
\end{equation}
for one quadrature. Observation of genuine squeezing would reveal a quantum GW state.

{ 
\section{A concise comparison of the Hertzberg--Litterer~\cite{Hertzberg:2021rbl} and DMSV squeezing formalisms}
\label{sec:appB}

{The purpose of this appendix is to investigate whether the squeezing bound derived in Ref.~\cite{Hertzberg:2021rbl} can be applied to the multimode gravitational state generated by a superradiant axion cloud in the DMSV model~\cite{Dorlis:2025zzz,Dorlis:2025amf,Dorlis:2026gth}. If a detector-normalised covariance matching were established, this bound could constrain an observable DMSV squeezing channel and thereby, with further model input, the cloud duration $T$. The phenomenological exclusion scale is quoted conditionally in Eq.~\eqref{Texc}, not as a mode-independent observational limit.}

Both
constructions describe Gaussian graviton states. This common structure
permits a comparison of their first and second moments, but does not
identify their squeezing parameters without specifying the same
normalised gravitational modes and observables. In particular, a bound
on a simplified wavepacket covariance is not automatically a bound on
the Takagi singular values of the physical DMSV kernel.

\subsection{The observational estimate and its assumptions}

Hertzberg and Litterer~\cite{Hertzberg:2021rbl} describe each independent
real Fourier oscillator of the gravitational field by a Gaussian
wavefunction. Suppressing its oscillator labels, its essential form is
\begin{equation}
 \psi(q,t)\propto
 \exp\!\left[-\frac{1}{2}A(t)(q-q_c(t))^2
          +ip_c(t)(q-q_c(t))\right],
 \qquad \operatorname{Re}A>0,
 \label{eq:appCwavefunction}
\end{equation}
where canonical coordinates have been made dimensionless and
$[q,p]=i$ and represent Fourier modes of graviton perturbations, corresponding to wavevector $\mathbf k$ (of magnitude $k$) and polarisation $p= + , \cross$, and their canonical momenta, respectively. 
 
The centre $(q_c,p_c)$ describes the coherent gravitational
wave, while the complex width $A$ specifies its quantum fluctuations.
For the particular initial, unrotated Gaussian used in the work of \cite{Hertzberg:2021rbl}, the
dimensionless width $\beta_{k,p}>0$ determines the relative variances of
the field and conjugate momentum. 
Their momentum-space prescription
concentrates the additional squeezing about a selected wavevector
$\mathbf k_*$ (and its reality-related opposite) and introduces the
profile-strength parameter $\zeta_p$~\cite{Hertzberg:2021rbl}:
\begin{equation}\label{betadef}
\beta_{k,p}=1+
\frac{e^{2\zeta_p}k_*^3}{2}(2\pi)^3
\Big[
\delta^3(\mathbf{k}-\mathbf{k}_*)
+\delta^3(\mathbf{k}+\mathbf{k}_*)
\Big].
\end{equation}
The parameter $\zeta_p$ is the dimensionless
strength of the squeezing. The parameter $\beta_{k,p}$ is a Gaussian-width
parameter, not a Bogoliubov coefficient or a Takagi singular value.

A perfectly monochromatic distribution is
an idealisation. Ref.~\cite{Hertzberg:2021rbl}
therefore consider a Gaussian
distribution around the characteristic
momentum. For a wave propagating in the positive
$z$ direction, their smoothed profile is
\begin{equation}\label{smoothbeta}
\beta_{k,p}=1+
\frac{e^{2\zeta_p}k_*^2 k}{(2\pi)^3}
\delta(k_x)\delta(k_y)
{\times\frac{1}{\sqrt{2\pi}\Delta k_{\rm HL}}}
\Bigg[
{e^{-\frac{(k_z-k_*)^2}{2(\Delta k_{\rm HL})^2}}}
+
{e^{-\frac{(k_z+k_*)^2}{2(\Delta k_{\rm HL})^2}}}
\Bigg].
\end{equation}
{Here $\Delta k_{\rm HL}>0$ determines the momentum-space width of the squeezed distribution and is distinct from the gravitational coupling $\kappa$.}
The narrow-profile limit approaches the
monochromatic construction.

For the smoothed profile \eqref{smoothbeta}, Ref.~\cite{Hertzberg:2021rbl} obtains a
contribution to the strain correlation proportional to
$e^{2\zeta_p}$. In the specified profile and normalisation, the
associated standard-deviation estimate at the centre of the wavepacket
is
\begin{equation}
 \sigma_{\rm HL}
 =\sqrt{4\pi}\,e^{\zeta_p}
   \frac{2\pi f_*}{\omega_{\rm Pl}},
 \qquad \omega_{\rm Pl}=(G\hbar)^{-1/2}.
 \label{eq:appCsigma}
\end{equation}
Comparing this estimate, at $f_*\simeq200\,{\rm Hz}$, with the
residual strain level adopted for the event GW150914, observed by LIGO (Hanford and Livingston (HL) interferometers)~\cite{LIGOScientific:2016aoc}, leads in that analysis to
\begin{equation}
 \zeta_p<41.
 \label{eq:appCzetabound}
\end{equation}
This is a \emph{profile-dependent phenomenological estimate} obtained
under the assumptions of Ref.~\cite{Hertzberg:2021rbl}; it is not a
directly measured bound on every squeezed gravitational mode, nor is it
a constraint derived specifically for axion-cloud radiation.

\subsection{Covariance matching and the multimode DMSV state}

The relation to conventional squeezing is clearest for one normalised 
oscillator. In an unrotated minimum-uncertainty Gaussian, choose the
$q$ quadrature to be squeezed. Then
\begin{equation}
 (\Delta q)^2=\frac{1}{2\beta},\qquad
 (\Delta p)^2=\frac{\beta}{2},
 \qquad
 (\Delta q)^2=\frac12 e^{-2r},\quad
 (\Delta p)^2=\frac12 e^{2r},
 \label{eq:appCsinglevariance}
\end{equation}
so that
\begin{equation}
 \beta=e^{2r}.
 \label{eq:appCbetar}
\end{equation}
This identity concerns the \emph{same single oscillator}, with the
same vacuum normalisation and a specified squeezing axis. A rotated
squeezed quadrature has nonzero $q$--$p$ covariance and requires
matching the complete covariance matrix rather than merely two widths.
In particular, the distribution-valued field profile $\beta_{k,p}$
cannot be substituted directly into Eq.~\eqref{eq:appCbetar} without
first choosing and normalising a finite wavepacket.

More generally, a pure Gaussian wavefunction for $n$ real canonical
oscillators can be written as
\begin{equation}
 \Psi(\mathbf q)\propto
 \exp\!\left[-\frac12(\mathbf q-\mathbf q_c)^T
 (X+iY)(\mathbf q-\mathbf q_c)
 +i\mathbf p_c^T(\mathbf q-\mathbf q_c)\right],
 \qquad X=X^T>0,\quad Y=Y^T.
 \label{eq:appCmultiwave}
\end{equation}
With $[q_i,p_j]=i\delta_{ij}$, the symmetrised covariance
$V_{ab}=\langle\{\Delta R_a,\Delta R_b\}\rangle/2$, for
$\mathbf R=(\mathbf q,\mathbf p)^T$, has blocks
\begin{equation}
 \begin{split}
 V_{qq}&=\tfrac12X^{-1},\qquad
 V_{qp}=-\tfrac12X^{-1}Y,\\
 V_{pp}&=\tfrac12\bigl(X+YX^{-1}Y\bigr),\qquad
 V_{pq}=V_{qp}^T.
 \end{split}
 \label{eq:appCdictionary}
\end{equation}
Thus the Gaussian width and phase determine the complete covariance.
Conversely, for a pure Gaussian state, the covariance and first moments
specify the wavefunction up to an overall phase.

In DMSV, the linear axion--graviton interaction produces the coherent
displacement $\gamma_I$, while the quadratic interaction produces the
complex symmetric pair kernel $\mathcal G_{IJ}=\mathcal G_{JI}$, with
$I=(\lambda,\mathbf k)$. Its Takagi decomposition is
\begin{equation}
 \mathcal G=W\,{\rm diag}(r_\alpha)W^T,\qquad r_\alpha\geq0.
 \label{eq:appCtakagi}
\end{equation}
The columns of $W$ specify the collective graviton supermodes.
For the squeezing-generator convention used in Section~\ref{sec:realisticint},
their normal and anomalous centred covariances are
\begin{align}
 N&=W\,{\rm diag}(\sinh^2r_\alpha)W^\dagger, \nonumber \\
 M&=W\,{\rm diag}(\sinh r_\alpha\cosh r_\alpha)W^T.
 \label{eq:appCNM}
\end{align}
The displacement fixes the first moments but does not change these
centred covariances. Hence the DMSV pair $(\gamma,\mathcal G)$ and the
Gaussian first moments and covariance $(\langle\mathbf R\rangle,V)$
are two descriptions of the same class of states. They describe
\emph{the same physical state} only after expressing them in a common
canonical basis and matching their first and second moments.

\subsection{When can the bound constrain an axion-cloud lifetime?}

The central distinction is that $\zeta_p$ in
Eq.~\eqref{eq:appCzetabound} controls the amplitude of a specified
squeezed-wavepacket correlation, whereas $r_\alpha$ in
Eq.~\eqref{eq:appCtakagi} quantifies squeezing of an individual
DMSV Takagi supermode. The latter is generally a superposition of
momenta and helicities, and is not necessarily the mode measured by a
terrestrial interferometer. In particular, the dominant GR-produced
pairs are nearly back-to-back; tracing over an unobserved propagation
direction can remove the subvacuum squeezing of a locally accessible
mode even when the global state remains squeezed.

To compare the two approaches, the physical covariance must first be
projected onto the same normalised detector response. Schematically,
for a detector sampling function $F_A^{ij}(x)$, one may define
\begin{equation}
 \hat X_A=\int d^4x\,F_A^{ij}(x)\,\delta\hat h_{ij}(x),
 \qquad
 \Sigma^{(g)}_{AB}=\frac12\langle\{\hat X_A,\hat X_B\}\rangle.
 \label{eq:appCdetector}
\end{equation}
The relevant $\Sigma^{(g)}$ must incorporate mode propagation,
polarisation, bandwidth, and the gravitational coupling to the
optomechanical readout. Only corresponding detector-projected
covariances can be placed under the same observational constraint.

For illustration, suppose a \emph{single normalised and accessible}
Takagi channel dominates the measured covariance enhancement, and
suppose the full projection calculation yields an asymptotic matching
of the form
\begin{equation}
 C_\alpha e^{2r_\alpha}=e^{2\zeta_p},
 \qquad
 r_\alpha=\zeta_p-\tfrac12\ln C_\alpha,
 \label{eq:appCconditional}
\end{equation}
where $C_\alpha>0$ incorporates the relative normalisation and
response projection. This is a \emph{conditional matching relation},
not a universal identity: even $C_\alpha=1$ would need to be
established, and several channels generally contribute to the measured
covariance. The relative squeezing phases also enter a realistic
quadrature response.

A further step would be required to infer a lifetime bound. The DMSV
kernel depends explicitly on the cloud duration through the finite-time
resonance
\begin{equation}
 \mathcal G_{IJ}(T)\propto
 T\,{\rm sinc}\!\left[\frac{T}{2}
 (k+k'-2\omega_{2p})\right]\times
 \bigl(\text{source and polarisation factors}\bigr).
 \label{eq:appCTkernel}
\end{equation}
Its Takagi spectrum and its overlap with observable modes depend on
the full momentum, angular and helicity structure. In particular,
knowing only an estimate such as
$\|\mathcal G(T)\|_{{\rm HS}}^2\lesssim C\mu_b T$
does not by itself yield an upper bound on $T$ from an upper bound on
observable squeezing: that estimate is an upper bound on the kernel
norm at fixed $T$, not the required lower relation between lifetime
and a detector-accessible covariance.

In summary, although the Gaussian-state formalisms of Ref.~\cite{Hertzberg:2021rbl} and DMSV are mathematically compatible, 
the numerical estimate $\zeta_p<41$ cannot presently be imposed directly, as
a mode-independent bound $r_\alpha<41$ on the DMSV Takagi spectrum. Such a bound would, in turn, establish a robust observational upper bound on the axion-cloud lifetime through the exclusion region \eqref{Texc}. Such a conclusion requires a converged physical squeezing
kernel, consistent finite-wavepacket normalisation, propagation to the
detector, and a calibrated comparison of the predicted output
covariance with the observational statistic to which the constraint
actually applies.
}

{ \section{Squeezed Coherent Graviton Production in the soft graviton channel
from a Superradiant Axion Cloud - Rough estimates}
\label{sec:appendC}

In this Appendix, we provide only qualitative estimates of the squeezing contributions to the total graviton occupation number encoded in the squeezed coherent state \eqref{eq:DSstate}. We focus on the soft-graviton channel \eqref{eq:softchannel}, in which the second graviton has a soft but nonzero frequency, owing to the finite lifetime of the axion cloud. We derive the corresponding finite-time resonance profiles and provide an illustrative numerical estimate of the angularly integrated soft squeezing factor within an isotropic approximation.
{This approximation illustrates the possible suppression of soft-channel squeezing relative to the dominant squeezed-vacuum states discussed in \cite{Dorlis:2025amf}, whose occupation numbers can reach up to $10^6-10^7$  squeezed gravitons (see Eq.~\eqref{eq:sqcorrgrav}). A full anisotropic analysis is deferred to a future work.}

\subsection{Review of the physical setup}

We consider a real axion field in a hydrogenic $2p$
bound state around a rotating black hole, which is the scenario adopted in the DMSV model~\cite{Dorlis:2025amf}
{The $2p$-cloud axion oscillation frequency is approximately}
\begin{equation}
{\omega_{2p}\simeq}
{\mu_b\left(1-\frac{\alpha_\mu^2}{8}\right),}
\end{equation}
{where $\alpha_\mu=GM\mu_b$ is the gravitational coupling defined in the Introduction and plays the r\^ole of a ``gravitational fine structure constant'' ~\cite{Detweiller,BritoCardoso}. In the analysis of \cite{Dorlis:2025amf} (which we adopt here) $\alpha_\mu$ is assumed to be in the perturbative (small-coupling) regime, $\alpha_\mu \ll 1$.}

For the dimensionless cloud lifetime
\begin{equation}\label{Xdef}
X=T\mu_b,
\end{equation}
{discussed in Section~\ref{sec:sqop}, the illustrative phenomenological lifetime estimate used is~\cite{Dorlis:2025amf,Hertzberg:2021rbl}}
\begin{equation}\label{eq:phenoconstrX}
X<6.7\times10^{17}.
\end{equation}
We distinguish two interactions:
\begin{itemize}
\item[(i)] The linear interaction $S^{(1)}$, \eqref{cohhT}, which produces
coherent gravitons.
\item[(ii)] The quadratic interaction $S^{(2)}$, \eqref{hhbb}, 
which produces
pairs of squeezed gravitons.
\end{itemize}

{The resulting state of interest is the displaced squeezed state of Eq.~\eqref{eq:DSstate}, written here with the same coherent amplitude $\gamma_I\equiv\mathcal G_I^D$:}
\begin{equation}
{|\Psi\rangle=\hat D(\gamma)\hat S_{\rm GR}^{(2)}|0\rangle.}
\end{equation}
{Here $\hat D$ produces coherent gravitational radiation and $\hat S_{\rm GR}^{(2)}$ is the squeezing operator generated by the GR interaction in Eq.~\eqref{hhbb}.}

The analysis of coherent graviton production from the linear interaction, in the resonant channel \eqref{eq:displacement_sector} on which we focus here, was presented in Section \ref{sec:cohgravdmsv}. This analysis led to the estimate \eqref{robustaxionocc} for the average number of coherent gravitons in the state \eqref{eq:DSstate}.
Below, we focus on the squeezing sector of the state \eqref{eq:DSstate}.

\subsection{Squeezed gravitons from the quadratic interaction}

The quadratic interaction generates the squeezing operator
\begin{equation}
S_{\rm GR}^{(2)}
=
\exp\left[
\frac12\sum_{I,J}
\mathcal G_{IJ}^{\rm GR}
a_I^\dagger a_J^\dagger
-\mathrm{h.c.}
\right].
\end{equation}

Schematically, the finite-time squeezing coefficient contains
the resonance factor
\begin{equation}
\mathcal G_{IJ}^{\rm GR}
\propto
\mathcal F_{IJ}^{\rm GR}T
\operatorname{sinc}
\left[
{\frac{(\Omega_k+\Omega_{k'}-2\omega_{2p})T}{2}}
\right].
\end{equation}

In the weak-squeezing regime,
\begin{equation}
N_{kk'}^{\rm squeezed}
\simeq|\mathcal G_{kk'}^{\rm GR}|^2.
\end{equation}

The spatial overlap entering the quadratic interaction is
\begin{equation}
{\mathcal  I}_{ij}(\bm k,\bm k')
=
\int d^3x\,
(\partial_i\psi_{2p})
(\partial_j\psi_{2p})
e^{-i(\bm k+\bm k')\cdot\bm x}.
\end{equation}

The relevant momentum-transfer parameter is
\begin{equation}
{Q=r_{\rm B}|\bm k+\bm k'|,}
\qquad
{r_{\rm B}=\frac{1}{\alpha_\mu\mu_b}.}
\end{equation}

\subsection{The common soft resonant channel}

We consider the channel \eqref{eq:softchannel}.
The finite-time energy mismatch is
\begin{align}
\Delta\Omega
{=k+k'-2\omega_{2p}}
=\frac{\epsilon}{T}
{+\frac{\mu_b\alpha_\mu^2}{4}.}
\end{align}

Thus the finite-time resonance profile is
\begin{equation}
\mathcal R_{\rm soft}^2(\epsilon,X)
=
\operatorname{sinc}^2
\left(
\frac{\epsilon}{2}
{+\frac{\alpha_\mu^2X}{8}}
\right).
\label{eq:Rsoft}
\end{equation}

Notice that the binding-energy correction is important
for sufficiently large $X$.

\subsection{Estimate of the soft squeezing factor}

{Define a dimensionless helicity-contracted spatial form factor (in the normalisation used for the present illustrative estimate) by}
\begin{equation}
{\widetilde{\mathcal I}^{\rm GR}_{\lambda\lambda'}(\mathbf k,\mathbf k')}
{\equiv\frac{e_{im}^{(\lambda)}(\hat{\mathbf k})e_{mj}^{(\lambda')}(\hat{\mathbf k}')\mathcal I^{ij}(\mathbf k+\mathbf k')}{\mu_b^2},}
\label{eq:soft_tildeI_def}
\end{equation}
{where $\mathcal I^{ij}$ is defined in Eq.~\eqref{eq:Iij}. At fixed soft- and hard-mode momentum magnitudes, the polarisation-summed dimensionless squeezing factor is}
\begin{equation}\label{Jsummed}
{\mathcal J_{\rm soft}(\hat{\mathbf k},\hat{\mathbf k}')}
=
\sum_{\lambda,\lambda'}
\left|
\widetilde{\mathcal I}^{\rm GR}_{\lambda\lambda'}
{(\mathbf k,\mathbf k')}
\right|^2.
\end{equation}

{For the soft channel, let $\theta$ denote the angle between $\mathbf k$ and $\mathbf k'$. The momentum-transfer parameter is}
\begin{equation}
Q=
{\frac{1}{\alpha_\mu}}
\sqrt{
4+\frac{\epsilon^2}{X^2}
+\frac{4\epsilon}{X}\cos\theta
}.
\end{equation}

For $X\gg1$, we have 
{$Q\simeq\frac{2}{\alpha_\mu}$. An example of a large-$Q$ estimate is}
\begin{equation}
\left|
\widetilde{\mathcal I}^{\rm GR}_{\rm soft}
\right|
\sim
{\frac{\alpha_\mu^2}{4Q^4}\mathcal A,}
\end{equation}
where $\mathcal A$ denotes a dimensionless angular and
polarization factor. 
For a favorable orientation, taking $\mathcal A\simeq1$,
we have $\left|
\widetilde{\mathcal I}^{\rm GR}_{\rm soft}
\right|
{\sim\frac{\alpha_\mu^6}{64}}$. 
{For $\alpha_\mu=0.1$, this gives}
$Q\simeq20,
$
and
$
\left|
\widetilde{\mathcal I}^{\rm GR}_{\rm soft}
\right|
{\simeq1.56\times10^{-8}}${. If one effective helicity channel dominates the  estimate, the corresponding representative value of the polarisation-summed factor \eqref{Jsummed} is}
\begin{equation}
\mathcal J_0\simeq2.44\times10^{-16}.
\label{eq:J0}
\end{equation}
This is a  large-momentum-transfer estimate
for a favourable orientation, rather than an exact
angular average.

\subsection{Angular integration: isotropic approximation}

The quantity entering the total squeezed-graviton
occupation is the angularly integrated factor
\begin{equation}
\overline{\mathcal J}_{\rm soft}
=
\int d\Omega\,d\Omega'\,
{\mathcal J_{\rm soft}(\hat{\mathbf k},\hat{\mathbf k}').}
\label{eq:Jbar}
\end{equation}

As a preliminary estimate, we adopt the simplifying
isotropic approximation
\begin{equation}\label{javsoft}
{\mathcal J_{\rm soft}(\hat{\mathbf k},\hat{\mathbf k}')}
{\simeq\mathcal J_0 = {\rm constant}  \quad \Rightarrow \quad \overline{\mathcal J}_{\rm soft}}
\simeq
16\pi^2\mathcal J_0 \,.
\end{equation}
On account of \eqref{eq:J0}, we obtain
\begin{equation}
\overline{\mathcal J}_{\rm soft}
\simeq3.85\times10^{-14}.
\label{eq:JbarNumerical}
\end{equation}
This numerical estimate of $\overline{\mathcal J}_{\rm soft}$ relies on two approximations: the leading-order large-momentum-transfer estimate of the $2p$ overlap and the assumption of isotropic angular dependence. The latter is not fully justified for a rotating $2p$ axion cloud, which possesses a preferred angular-momentum axis. Consequently, its transverse-traceless polarization contractions need not be isotropic, and a more accurate estimate requires an explicit evaluation of the full angular dependence. Nonetheless, these approximations suffice to establish the strong suppression of the average squeezed-graviton occupation number in the common soft graviton resonant channel \eqref{eq:softchannel}.

\subsection{Angularly integrated soft squeezed-graviton number}

We consider the soft-frequency bin
\begin{equation}
0<\epsilon<1.
\end{equation}

After integrating over the resonant hard-graviton
frequency and over both solid angles, the soft-bin
occupation is estimated as
\begin{align}
N_{\rm soft}^{\rm bin}
\simeq
\frac{1}{128\pi^4}
\left(\frac{\mu_b}{M_{\rm Pl}}\right)^4
N_{2p}^{\,2}
\,
\overline{\mathcal J}_{\rm soft}
\int_0^1d\epsilon\,\epsilon\,
\operatorname{sinc}^2
\left(
\frac{\epsilon}{2}
{+\frac{\alpha_\mu^2X}{8}}
\right).
\label{eq:NsoftExact}
\end{align}

Define the finite-time bin function
\begin{equation}
{\mathcal F_{\rm soft}(X,\alpha_\mu)}
=
\int_0^1d\epsilon\,\epsilon\,
\operatorname{sinc}^2
\left(
\frac{\epsilon}{2}
{+\frac{\alpha_\mu^2X}{8}}
\right).
\label{eq:Fbin}
\end{equation}

Then the angularly integrated result is simply
\begin{equation}
N_{\rm soft}^{\rm bin}
=
\frac{\overline{\mathcal J}_{\rm soft}}{128\pi^4}
\left(\frac{\mu_b}{M_{\rm Pl}}\right)^4\,
N_{2p}^{\,2}\,
{\mathcal F_{\rm soft}(X,\alpha_\mu).}
\label{eq:NsoftFinal}
\end{equation}
In particular, for negligible binding-energy detuning,
\begin{equation}
{\mathcal F_{\rm soft}(0,\alpha_\mu)}
=
\int_0^1d\epsilon\,\epsilon\,
\operatorname{sinc}^2(\epsilon/2)
\simeq0.4796.
\end{equation}
Thus
\begin{equation}
N_{\rm soft}^{\rm bin}
\simeq
\frac{\overline{\mathcal J}_{\rm soft}}{128\pi^4}
(0.4796)
\left(\frac{\mu_b}{M_{\rm Pl}}\right)^4
N_{2p}^{\,2}.
\end{equation}

Using the isotropic estimate \eqref{eq:JbarNumerical} 
we obtain
\begin{equation}
N_{\rm soft}^{\rm bin}
\simeq
1.48\times10^{-18}
\left(\frac{\mu_b}{M_{\rm Pl}}\right)^4
N_{2p}^{\,2},
\label{eq:NsoftZero}
\end{equation}
in the negligible-detuning limit.

\subsection{Numerical examples including finite-lifetime detuning}

{For $\alpha_\mu=0.1$, the argument of the sinc function}
contains the parameter
\begin{equation}
{a =\frac{\alpha_\mu^2X}{8}}
=0.00125X.
\end{equation}

The soft-bin function is
\begin{equation}
{\mathcal F_{\rm soft}(X,0.1)}
=
\int_0^1d\epsilon\,\epsilon\,
\operatorname{sinc}^2(a+\epsilon/2).
\end{equation}

For large $a$, the useful conservative bound
\begin{equation}
{\mathcal F_{\rm soft}(X,0.1)}
\leq\frac{1}{2a^2}
\end{equation}
follows from $\operatorname{sinc}^2 z\leq1/z^2$
for positive $z$.

The angularly integrated occupation can be written
numerically as
\begin{equation}
\boxed{
N_{\rm soft}^{\rm bin}
\simeq
3.09\times10^{-18}\,
{\mathcal F_{\rm soft}(X,0.1)}
\left(\frac{\mu_b}{M_{\rm Pl}}\right)^4
N_{2p}^{\,2}.
}
\label{eq:NsoftNumerical}
\end{equation}

The following table summarizes illustrative cases.
For large detuning, the entries are conservative upper
bounds obtained from the preceding inequality.

\begin{center}
\begin{tabular}{cccc}
\toprule
$X=T\mu_b$ & $a=0.00125X$
& {$\mathcal F_{\rm soft}(X,0.1)$}
& $N_{\rm soft}^{\rm bin}/
[(\mu_b/M_{\rm Pl})^4N_{2p}^2]$
\\
\midrule
$10^2$ & $0.125$
& $0.464$
& $1.43\times10^{-18}$
\\
$10^3$ & $1.25$
& $0.200$
& $6.18\times10^{-19}$
\\
$10^4$ & $12.5$
& $<3.20\times10^{-3}$
& $<9.88\times10^{-21}$
\\
$10^6$ & $125$
& $<3.20\times10^{-5}$
& $<9.88\times10^{-23}$
\\
$10^{12}$ & $1.25\times10^9$
& $<3.20\times10^{-19}$
& $<9.88\times10^{-37}$
\\
$6.7\times10^{17}$
& $8.375\times10^{14}$
& $<7.12\times10^{-31}$
& $<2.20\times10^{-48}$
\\
\bottomrule
\end{tabular}
\end{center}
The table gives the squeezed occupation after angular
integration, within the isotropic approximation.
The last column is the coefficient multiplying
$(\mu_b/M_{\rm Pl})^4N_{2p}^{\,2}$.

The central resonance is appreciable only for sufficiently
small $a$. In particular, the first zero of the sinc
function occurs at
\begin{equation}
a+\frac{\epsilon}{2}=\pi.
\end{equation}

{For $\alpha_\mu=0.1$, the condition that the soft bin starts}
within the first resonance lobe is
\begin{equation}
{T\mu_b<\frac{8\pi}{\alpha_\mu^2}}
\simeq2.51\times10^3.
\end{equation}
{Therefore, at the illustrative endpoint $X=6.7\times10^{17}$ of the conditional phenomenological lifetime estimate \eqref{eq:phenoconstrX}, the central resonance is strongly detuned. This does not imply the same suppression for all shorter lifetimes; the finite-time sinc profile must be retained.}

}

\bibliographystyle{iopart-num}

\bibliography{QGdetectDICE2026.bib}

\end{document}